\documentclass[a4paper,11pt]{article}
\usepackage{a4wide}
\usepackage{array}
\usepackage{soul}
\usepackage{xcolor}
\usepackage{mathtools}
\usepackage{amsmath}
\usepackage{amsfonts}
\usepackage{amssymb}
\usepackage{graphicx,bm}
\usepackage{float}

\usepackage{booktabs}
\usepackage[small,bf]{caption}
\usepackage{cite}
\usepackage{ulem,xpatch}
\usepackage{subcaption} 
\usepackage{enumitem} 

\usepackage{graphicx}

\usepackage[bookmarks=true, hidelinks]{hyperref}

\allowdisplaybreaks
\numberwithin{equation}{section}

\DeclareMathOperator{\diff}{\text{d}}
\newcommand{\Um}{U(1)_{L_\mu-L_\tau}}

\begin{document}

\begin{titlepage}

\begin{center}
{
\bf\LARGE 
Constraining dark sectors from the search of energetic neutrinos induced by dark matter annihilation in the galactic halo }
\\[8mm]
Guey-Lin Lin\footnote{E-mail: \texttt{glin@nycu.edu.tw}},
Thi Dieu Hien Van\footnote{E-mail: \texttt{hieniop96.sc09@nycu.edu.tw}} 
\\[1mm]
\end{center}

\vspace*{0.50cm}
\centerline{\it Institute of Physics, National Yang Ming Chiao Tung University, Hsinchu 300, Taiwan}

\begin{abstract}

Vector boson mediation between visible and dark sectors is a popular theoretical proposal awaiting experimental tests. These tests are made possible by two potential enhancements on the thermally averaged annihilation cross section $\langle\sigma v_{\rm rel}\rangle$ as the universe cools down. One is the resonance enhancement in the limit $2m_\chi \simeq m_V$, and another is the  Sommerfeld enhancement for the regime $m_\chi\gg m_V$ and $\alpha_\chi \gg v_{\rm rel}$. Here, $m_\chi$ and $m_V$ are masses of dark matter (DM) and vector boson mediator, respectively, while $\alpha_\chi$ corresponds to $ g_\chi^2/(4\pi)$ with $g_\chi$ the DM coupling to vector boson mediator. Using ANTARES and IceCube published upper bounds on $\langle\sigma(\chi \bar{\chi} \to \nu \bar{\nu}) v_{\rm rel}\rangle$ from their searches for $\chi \bar{\chi} \to \nu \bar{\nu}$ in the galactic halo and ANTARES upper bounds on $\langle \sigma(\chi \bar{\chi} \to VV \to \nu_\mu \bar\nu_\mu \nu_\mu \bar\nu_\mu)v_{\rm rel}\rangle$ from their search for neutrino signature produced in the same region, we derive constraints on dark-sector mass and coupling parameters. 
\end{abstract}

\end{titlepage}
\setcounter{footnote}{0}

\section{Introduction}
\label{sec:Introduction}

Various experimental approaches are currently pursued for indirect detections of dark matter (DM)\cite{Gunn:1978,Stecker:1978,Zeldovich:1980,Ackermann:2011,Abbasi:2011,AAbdo:2010,Abramowski:2011,Vivier:2011,Ajello:2011,Abdo:2010,Tanaka:2011,Aleksic:2011,Aleksic:2010,Abbasi:2011kcp,Abbasi:2023,IceCube:2025fcn,Gozzini:2021,Gozzini:2023nka,KM3NeT:2024xca,Adriani:2009,Adriani:2010,Ackermann:2010,AckermannFermi:2012,AckermannLAT:2012,Aharonian:2008,Aharonian:2009}, which reply on the detection of DM annihilation or decay products.   
Among many indirect probes, the detections of neutrinos are of particular interest. The weak interacting nature of neutrinos allows these particles to propagate essentially unabsorbed from galactic or extra-galactic sources to the Earth. As a consequence, their spectral features at the source are retained. In particular, sharp spectral peaks such as those induced by monochromatic neutrino lines would provide a distinctive signal for DM annihilation into two neutrinos, $\chi \bar{\chi}\to \nu\bar{\nu}$~\cite{Abbasi:2023,IceCube:2025fcn}. This feature is difficult to mimic by astrophysical backgrounds. Deployments of large-volume neutrino telescopes such as IceCube Neutrino Observatory \cite{Aartsen:2017} and ANTARES~\cite{ANTARES:2011hfw} enabled unprecedented sensitivities to such an annihilation signal and placed stringent limits on the thermally averaged DM annihilation rate, $\langle\sigma v_{\rm rel}\rangle$, over a wide range of DM masses. Here $v_{\rm rel}$ is DM relative velocity. In addition to the above annihilation channel, there is also an interesting channel $\chi \bar{\chi}\to \nu\bar{\nu}\nu\bar{\nu}$ to be probed by neutrino telescopes. This process is generally induced by the annihilation of DM into a pair of dark bosons, i.e. $\chi\bar{\chi}\to VV$, with each dark boson $V$ further decaying into a pair of neutrinos. The dark boson here is referred to as the mediator particle that connects the dark sector to the visible one~\cite{Pospelov:2007mp,Arkani-Hamed:2008hhe,Pospelov:2008jd,Rothstein:2009pm,vandenAarssen:2012vpm,Dasgupta:2012bd}. Experimental searches for this channel are capable of probing the dark sector structure. 

It is important to note that the thermally averaged annihilation rates, $\langle \sigma(\chi \bar{\chi}\to \nu\bar{\nu}) v_{\rm rel}\rangle$ and $\langle\sigma(\chi\bar{\chi}\to VV)v_{\rm rel} \rangle$, are constrained by the observed thermal relic density which requires $\langle\sigma v_{\rm rel}\rangle\approx 3\times 10^{-26}{\rm cm}^3/{\rm s}$ for Majorana DM. For Dirac DM, the required $\langle\sigma v_{\rm rel}\rangle$ is twice larger for the same relic density. The precise value of $\langle\sigma v_{\rm rel}\rangle$ as a function of DM mass at the thermal freeze-out was given in Ref.~\cite{Steigman:2012}. The crucial issue for probing $\chi \bar{\chi}\to \nu\bar{\nu}$ or $\chi\bar{\chi}\to VV$ is whether the above annihilation cross sections are constant over time or not. In this regard,   
there are two known mechanisms that enhance $\langle\sigma v_{\rm rel}\rangle$ at the present epoch over that at the thermal freeze-out. When $2m_\chi \simeq m_{V}$, the annihilation process via $\chi \bar{\chi}\to V\to \nu\bar{\nu}$ contains Breit–Wigner resonant factor~\cite{Murayama:2009}, leading to a sharp increase in $\langle\sigma v_{\rm rel}\rangle$. Specifically speaking, this enhancement occurs for $2m_\chi$ slightly larger than $m_V$. As the universe cools down from the time of thermal freeze-out to the present epoch, the invariant mass of the DM pair is shifted closer to the Breit-Wigner peak of the dark boson. Hence $\langle \sigma(\chi \bar{\chi}\to V\to \nu\bar{\nu})v_{\rm rel}\rangle$ in the present epoch is enhanced. On the other hand, for $2m_\chi$ slightly smaller than $m_V$, the invariant mass of the DM pair is shifted  farther away from the resonant peak as the universe cools, resulting in the suppression of $\langle \sigma(\chi \bar{\chi}\to V\to \nu\bar{\nu})v_{\rm rel}\rangle$ at the present epoch. The second enhancement mechanism is effective in the regime $m_\chi \gg m_{Z'}$. In this case, the long-range force induced by $V$ exchange gives rise to the Sommerfeld enhancement~\cite{Cassel:2010,Slatyer:2010,TuLin:2012,TuLin:2013,JFeng1:2010,JFeng2:2010,Bringmann:2017}, which can significantly enhance $\langle\sigma v_{\rm rel}\rangle$ at low DM relative velocities characteristic of the Galactic halo. Both mechanisms can enhance neutrino signals to the level that is reachable by the current IceCube and ANTARES/KM3NeT experiments. 

In this article, we focus on two typical dark boson models as illustrative examples. The first model is an extension of the Standard Model by introducing an additional $U(1)_{L_\mu-L_\tau}$ gauge symmetry~\cite{He1:1991,He2:1991,Ma:2002,Baek:2001,Salvioni:2010,Heeck:2011,Harigaya:2014,Bauer:2018,Amaral:2021,Greljo:2022,Langacker:2009,Foldenauer:2019,Asai:2021,Holst:2022,Drees:2022,Hapitas:2022,Heeck:2022}. This anomaly-free extension contains a new gauge boson, $Z'$, that couples only to the second- and the third-generation leptons and their associated neutrinos. We consider the case in which DM is a Dirac fermion charged under the new gauge symmetry. This enables two- and four-neutrino productions through $\chi \bar{\chi}\to Z'\to \nu\bar{\nu}$, $\chi \bar{\chi}\to Z'Z'\to \nu\bar{\nu}+l\bar{l}$, and $\chi \bar{\chi}\to Z'Z'\to \nu\bar{\nu}\nu\bar{\nu}$, respectively. The second example is a dark $Z$ boson model where the mass mixing between the dark boson and the Standard Model $Z$ boson is introduced~\cite{Babu1998,Davoudiasl2012,Davoudiasl2013}. The mixing between the dark $Z$ and the Standard Model $Z$ boson enables decays of the former into a neutrino pair with an appreciable branching fraction.  
For detailed discussions, see, for example,  Refs.~\cite{Chen:2015bwa,Lee:2020tpn,YenHsun:2021}.  

We shall analyze the DM annihilation signal in the mass range explored by IceCube and ANTARES experiments.
These works search for neutrino fluxes from DM annihilation in the Galactic halo by analyzing track and cascade events resulting from DM annihilation $\chi\bar{\chi}\to \nu\bar{\nu}$~\cite{Abbasi:2023,Gozzini:2023nka}, and track events from 
 $\chi\bar{\chi} \to VV \to\nu_\mu\bar{\nu}_\mu \nu_\mu\bar{\nu}_\mu$~\cite{ANTARES:2022aoa}. The latter has analyzed three cases with $m_V=50$~GeV, $250$~GeV, and $1$~TeV, respectively.
  Although the published 90$\%$ C.L. upper limits on $\langle \sigma (\chi\bar{\chi}\to \nu\bar{\nu})v_{\rm rel}\rangle$ and  $\langle \sigma (\chi\bar{\chi}\to VV)v_{\rm rel}\rangle$ by the above-mentioned searches
 lie above the thermal freeze-out value~\cite{Steigman:2012}, the annihilation $\chi\bar{\chi}\to \nu\bar{\nu}$ and $\chi\bar{\chi}\to VV\to\nu\bar{\nu}\nu\bar{\nu}$ in the Galactic halo could still be constrained by IceCube and ANTARES data due to resonant and Sommerfeld enhancements mentioned above. This work shall present these constraints. 

The remainder of the paper is arranged as follows. In Sec.~\ref{sec:U1} and Sec.~\ref{sec:generalDB}, we introduce $\Um$ model and the general dark boson model, respectively. 
We note that the latter is characterized by both kinetic and mass mixing parameters.  For illustrations, we shall focus on the dark $Z$ limit where only the mass mixing parameter is present.  
In Sec.~\ref{sec:thermal}, we consider $U(1)_{L_\mu-L_\tau}$ model and discuss resonance enhancement on the DM annihilation rate $\langle\sigma (\chi\bar{\chi}\to  f\bar{f})v_{\rm rel}\rangle$ in the Galactic halo with $f$ one of the 2nd- and 3rd-generation Standard Model charged leptons or neutrinos. 
The total DM annihilation rate $\langle\sigma v_{\rm rel}\rangle\equiv \langle\sigma (\chi\bar{\chi}\to  \sum f\bar{f})v_{\rm rel}\rangle$  at the present epoch is shown to be much larger than the corresponding annihilation rate at the thermal freeze-out.  Furthermore, we present the effective IceCube and ANTARES upper limits on $\langle\sigma v_{\rm rel}\rangle$ under  $U(1)_{L_\mu-L_\tau}$ model, which are derived from rescaling IceCube and ANTARES model-independent search limits on 
$\chi\bar{\chi}\to \nu\bar{\nu}$ in the Galactic halo~\cite{Abbasi:2023,Gozzini:2023nka}.  We obtain constraints on $U(1)_{L_\mu-L_\tau}$ model by comparing the above rescaled experimental search limits with theoretical-predicted resonance-enhanced  $\langle\sigma v_{\rm rel}\rangle$.   
For reference, we also show the rescaled upper limits on $\langle\sigma v_{\rm rel}\rangle$ from HESS and Fermi-LAT gamma-ray searches for  
$\chi\bar{\chi}\to \tau^+\tau^-$  in the Galactic halo~\cite{Ackermann:2015,Abdallah:2020}.  In Sec.~\ref{sec:Somerfeld}, we discuss the kinematic regime $m_\chi>m_{Z'}$ so that the annihilation channel $\chi\bar{\chi}\to Z' Z'$ opens up with neutrinos produced by 
$Z'$ decays. Here $Z'$ represents vector mediator either in $U(1)_{L_\mu-L_\tau}$ or dark $Z$ models, both of which will be considered in this section.  Although the $s$-channel annihilation $\chi\bar{\chi}\to Z^{'*}\to \nu\bar{\nu}$ also contributes to neutrino flux, it is reasonable to assume the dominance of $t$-channel process $\chi\bar{\chi}\to Z' Z'$ as we shall argue later.  
We examine the Sommerfeld enhancement to $\chi\bar{\chi}\to Z' Z'$, which are significant when $m_\chi\gg m_{Z'}$ and $\alpha_\chi \gg v$. Using ANTARES' search limit  for $\chi\bar{\chi} \to VV \to\nu_\mu\bar{\nu}_\mu \nu_\mu\bar{\nu}_\mu$~\cite{ANTARES:2022aoa}, we obtain effective upper limits on $\langle  \sigma (\chi\bar{\chi} \to Z'Z') v_{\rm rel}\rangle$ with rescalings to both $U(1)_{L_\mu-L_\tau}$ and dark $Z$ models.  Constraints on these two models are obtained by comparing the effective upper limits on $\langle  \sigma (\chi\bar{\chi} \to Z'Z') v_{\rm rel}\rangle$ with theoretical predictions to the same annihilation rate at the present epoch with Sommerfeld enhancement.  
 We conclude in Sec.~\ref{sec:conclusion}. Appendix A discusses the energy spectrum of neutrinos produced by 
$\chi\bar{\chi}\to Z' Z'\to \nu\bar{\nu}\nu\bar{\nu}$ and Appendix B addresses the scaling factor needed for converting the model-independent search limits by IceCube and ANTARES to the effective limits with respect to 
 $U(1)_{L_\mu-L_\tau}$ and dark $Z$ models.

\section{%
\texorpdfstring{$U(1)_{L_\mu-L_\tau}$}{U(1) L-mu-L-tau}
and general dark boson models}
\subsection{%
DM-extended
\texorpdfstring{$U(1)_{L_\mu-L_\tau}$}{U(1) L-mu-L-tau}
model and the existing constraints on its parameter space}

\label{sec:U1}

We begin by considering $\Um$ extension of the Standard Model (SM). This anomaly-free symmetry introduces a new gauge boson $Z'$, which couples to the second- and third-generation leptons and their associated neutrinos, with gauge coupling $g_{Z'}$.
The Lagrangian of the model is given by~\cite{He1:1991,He2:1991,Ma:2002,Baek:2001,Salvioni:2010,Heeck:2011,Harigaya:2014,Bauer:2018,Amaral:2021,Greljo:2022,Langacker:2009,Foldenauer:2019,Asai:2021,Holst:2022,Drees:2022,Hapitas:2022,Heeck:2022}
\begin{equation}
    \mathcal{L}_{Z'}= - \frac{1}{4}{Z'}_{\mu\nu} {Z'}^{\mu\nu}  + \frac{1}{2} m_{Z'}^2 {Z'}_\mu {Z'}^\mu + g_{Z'} {Z'}_\mu(\bar \mu \gamma^\mu \mu - \bar \tau \gamma^\mu \tau +  \bar \nu_\mu \gamma^\mu P_L \nu_\mu - \bar \nu_\tau \gamma^\mu P_L \nu_\tau)\;.
\end{equation}

In this framework, the new gauge boson $Z'$ acts as a mediator between DM and Standard Model (SM) particles. The DM candidate $\chi$ (Dirac fermion) interacts with the $Z'$ boson according to the Lagrangian
\begin{equation}
    \mathcal{L}_{\chi}= \bar{\chi}(i\gamma^\mu\partial_\mu-m_\chi)\chi + g_\chi {Z'}_\mu \bar{\chi}\gamma^\mu\chi \;.
\end{equation}
\begin{figure}[htbp]
	\centering
	\includegraphics[width=0.5\linewidth]{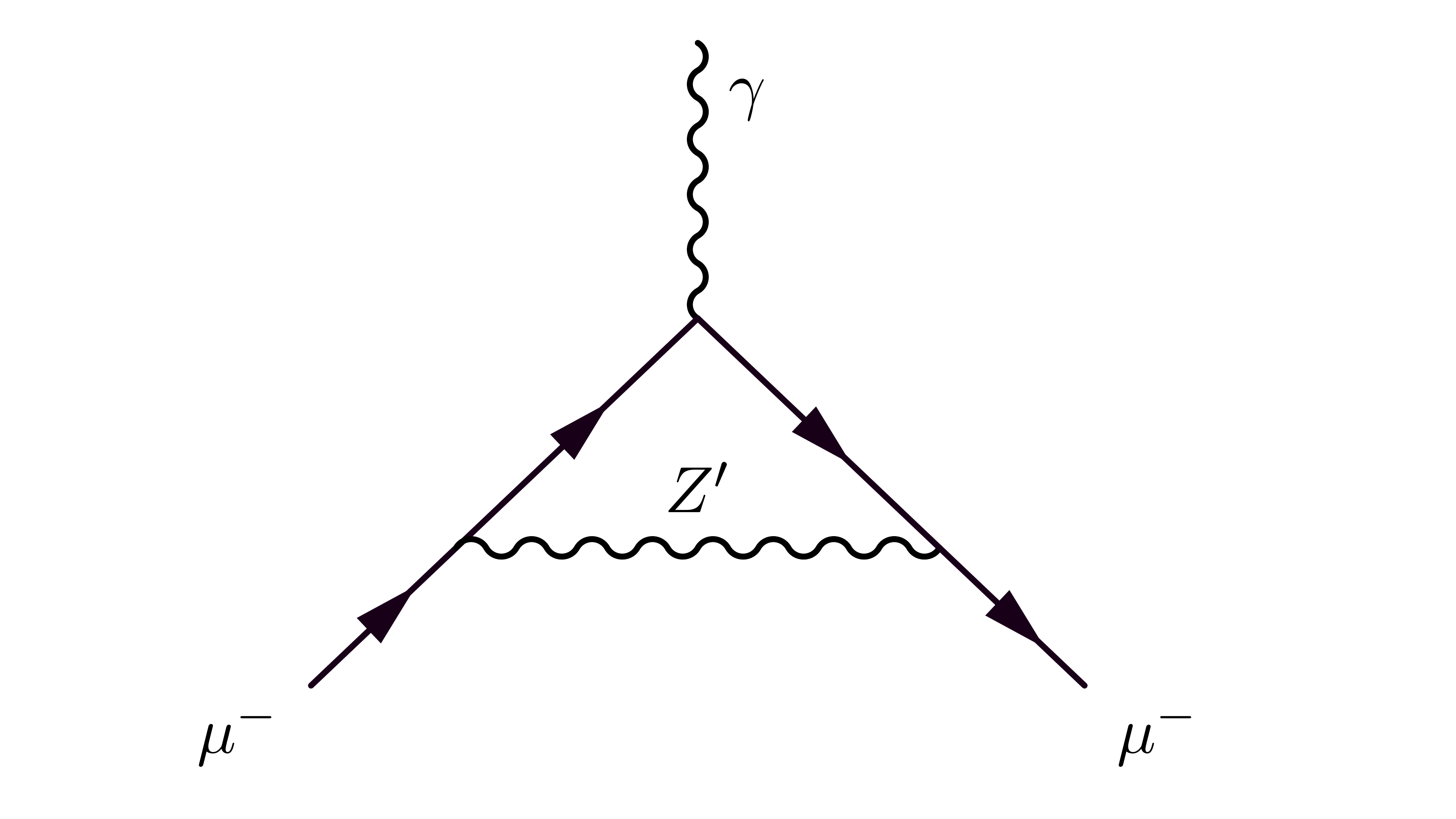}
\end{figure}

We note that the range for $g_{Z'}$ has been determined by proposing $U(1)_{L_\mu-L_\tau}$ model as the solution for the discrepancy between theoretical prediction and experimental measurement on muon anomalous magnetic moment. On the other hand, such a discrepancy has been significantly mitigated according to recent studies~\cite{Aguillard:2025,Aliberti:2025}.
The discrepancy between the experimental measurement and theoretical SM prediction on $a_{\mu}$ is given by
\begin{equation}
    \Delta a_\mu = a_\mu^{\rm(EXP)} - a_\mu^{\rm(SM)} = (3.85\pm 6.30) \times 10^{-10}. \;
\end{equation}
From the central value and uncertainty of $\Delta a_{\mu}$, the new physics contribution to $\Delta a_{\mu}$ by $Z^{\prime}$ boson, denoted as $\Delta a^{\rm new}_{\mu}$,  is bounded by
\begin{equation}
    \Delta a^{\rm new}_\mu \leq 14\times 10^{-10} \;
\label{bound}
\end{equation}
at $90\%$ confidence level. 
The analytic expression of $\Delta a^{\rm new}_\mu$ is given by~\cite{Fayet:2007,Pospelov:2009}
\begin{equation}
    \Delta a_\mu^{\rm new}=\frac{g_{Z'}^2}{8\pi^2}\int_0^1\;\diff x\frac{2m_\mu^2x^2(1-x)}{x^2m_\mu^2+(1-x)m_{Z'}^2}\;.
\label{analytic}
\end{equation}
\begin{figure}[htbp]
    \centering
    \includegraphics[width=0.6\linewidth]{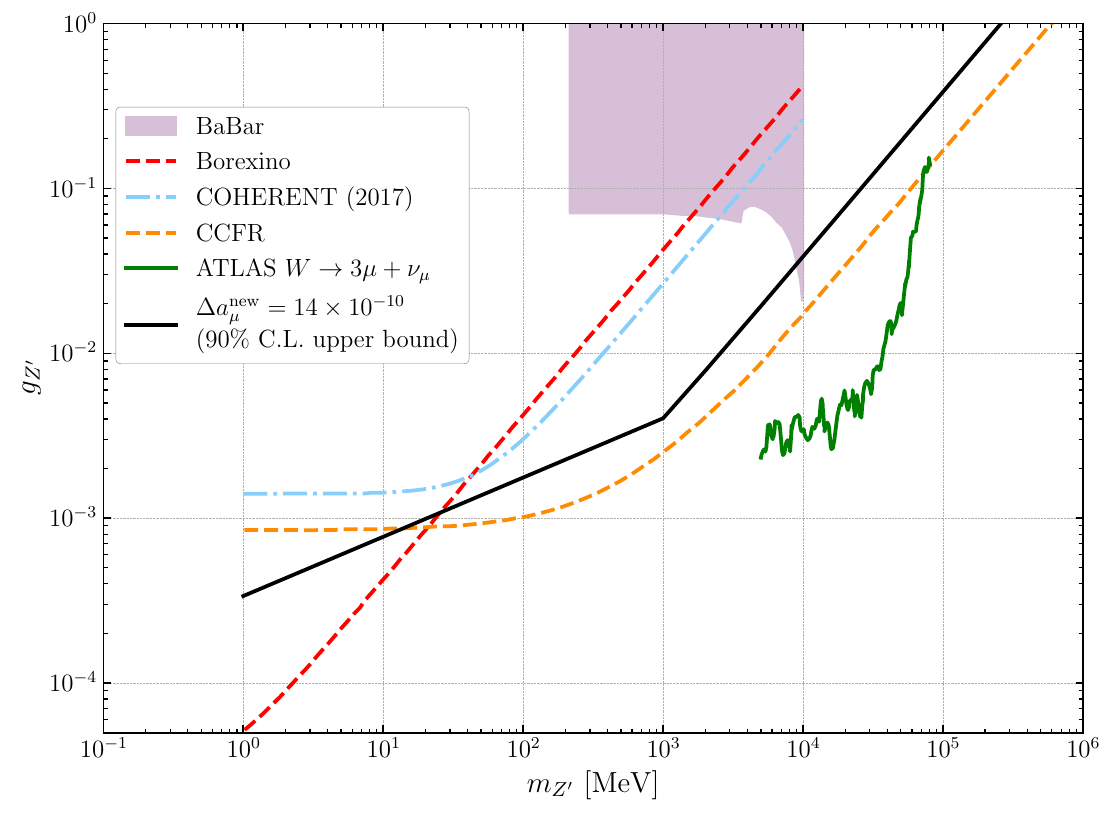}
    \caption{ The current bounds on the coupling $g_{Z'}$ of $U(1)_{L_\mu-L_\tau}$ model as a function of the $Z'$ mass.}
    \label{fig:Zparameters}
\end{figure}

Using Eqs.~(\ref{bound}) and (\ref{analytic}), we obtain $90\%$ C.L. limit of $g_{Z^{\prime }}$ as a function of $Z'$ mass, which is depicted  by the black curve in Fig.~\ref{fig:Zparameters}.  

In this figure we also compare this constraint with those given by other experiments such as BaBar~\cite{BaBar:2009tre,Essig:2009}, COHERENT~\cite{COHERENT:2017ipa,Abdullah:2018}, Borexino~\cite{Agostini:2019,Abdullah:2018}, LHC-ATLAS~\cite{ATLAS:2024uvu}, and CCFR measurement of neutrino
trident production~\cite{Altmannshofer:2014,Mishra:1991}. It is seen that CCFR and LHC generally yield more stringent constraints on $Z^{\prime}$ parameters than the black curve due to muon $g-2$. 

In $U(1)_{L_\mu-L_\tau}$ model, DM annihilates to lepton pairs $l^+l^-$ and neutrino pairs $\nu_l\bar{\nu}_l$ with $l=\mu$, $\tau$.  
The Feynman diagram for the above annihilation is given below:
\begin{figure}[htbp]
	\centering
	\includegraphics[width=0.7\linewidth]{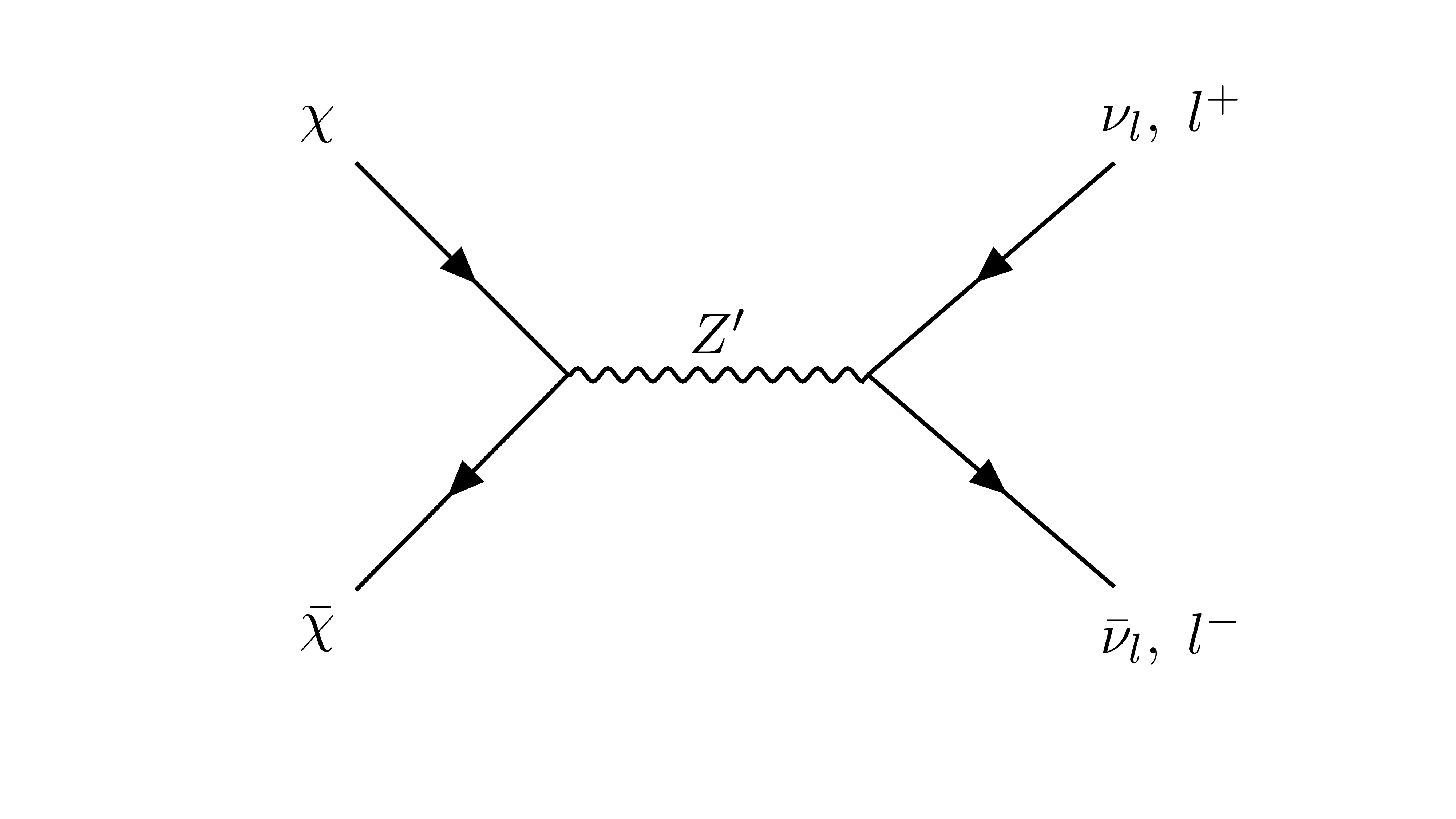}
\end{figure}

The cross sections for DM annihilation into leptons and neutrinos are given by
\begin{align}
    \sigma(s)_{\chi\Bar{\chi}\rightarrow l^+l^-} &= \frac{g_{Z'}^4q_\chi^2}{12\pi}\sqrt{\frac{s-4m_l^2}{s-4m_\chi^2}}\; \frac{s^2+2(m_\chi^2+m_l^2)s +4m_\chi^2m_l^2}{s\;[(s-m_{Z'}^2)^2+\Gamma_{Z'}^2 m_{Z'}^2]}\;,\\
    \sigma(s)_{\chi \Bar{\chi}\rightarrow \nu \Bar{\nu}} &= \frac{g_{Z'}^4q_\chi^2}{12\pi}\sqrt{\frac{s}{s-4m_\chi^2}}\; \frac{s^2+2m_\chi^2 s}{s\;[(s-m_{Z'}^2)^2+\Gamma_{Z'}^2 m_{Z'}^2]}\;.
    \label{eq:crosssectionDMto2nu}
\end{align}

The total width of $Z^{\prime}$ is the sum of its partial widths to leptons and neutrinos as given below for $m_{Z'}<2m_\chi$, i.e.,
\begin{equation}
    \Gamma_{Z'\rightarrow l^+l^-} = \frac{g_{Z'}^2m_{Z'}}{12\pi}
    \left( 1 + \frac{2m_l^2}{m_{Z'}^2}\right) \sqrt{1-\frac{4m_l^2}{m_{Z'}^2}},
    \label{eq:br_lep}
\end{equation} 
\begin{equation}
    \Gamma_{Z'\rightarrow \Bar{\nu}_l\nu_l} = \frac{g_{Z'}^2m_{Z'}}{24\pi},
\label{eq:br_nu}
\end{equation}
with $l = \mu$ or $\tau$. With $m_{Z'} > 2m_\chi$, the decay channel $Z^{\prime}\to \chi\bar{\chi}$ opens up with the following partial width
\begin{equation}
    \Gamma_{Z'\rightarrow \chi \bar\chi} = \frac{g_\chi^2m_{Z'}}{12\pi}
    \left( 1 + \frac{2m_\chi^2}{m_{Z'}^2}\right) \sqrt{1-\frac{4m_\chi^2}{m_{Z'}^2}}\;.
\label{eq:br_chi}    
\end{equation}
In this model, the branching fraction of $Z^{\prime}$ decaying to neutrinos is significant, since the hadronic $Z^{\prime}$ decay modes are absent. 

\subsection{\texorpdfstring
{General dark-boson model and its dark-$Z$ limit}
{General dark-boson model and its dark-Z limit}}

\label{sec:generalDB}

We next consider a general dark-boson model, in which the mediator $Z^{\prime}$ couples to SM fermions via kinetic and mass mixing with SM neutral gauge bosons. The model Lagrangian describing the interactions of DM and $Z^{\prime}$ boson is given by~\cite{Babu1998,Davoudiasl2012,Davoudiasl2013,YenHsun:2021}
\begin{equation}
    \mathcal{L}
= \bar{\chi}(i\gamma^\mu D_\mu-m_\chi)\chi - \frac14 Z'_{\mu\nu}Z'^{\mu\nu} + \frac12 m_{Z'}^2 Z'_\mu Z'^\mu  + Z'_\mu\left(\epsilon_\gamma e J^\mu_{\rm EM} + \epsilon_Z \frac{g}{\cos\theta_W}J^\mu_{\rm NC}
    \right),
\end{equation}
with $D_\mu=\partial_\mu-ig_\chi Z^{\prime}_{\mu}$.
Here $J^\mu_{\rm EM}$ and $J^\mu_{\rm NC}$ are the SM electromagnetic and neutral currents, respectively. The parameters $\epsilon_\gamma$ and $\epsilon_Z$ characterize the kinetic mixing and $Z'-Z$ mass mixing, respectively. In particular, the $Z'-Z$ mass mixing enables $Z'$-neutrino couplings, allowing appreciable branching fractions of $Z^{\prime}\to \nu\bar{\nu}$. In this work, we shall take the dark $Z$ limit of this model as a benchmark, i.e. $\epsilon_\gamma=0$. The experimental constraints on $\epsilon_{Z}$ have been given in~\cite{Abdullah:2018}. The annihilation cross sections $\sigma(\chi\bar{\chi}\to f\bar{f})$ and decay widths $\Gamma (Z^{\prime}\to f\bar{f})$ are similar to those of $U(1)_{L_\mu-L_\tau}$ with appropriate replacements of coupling constants. The branching fractions of $Z^{\prime}\to \nu_l\bar{\nu}_l$ are significantly reduced due to the presence of hadronic decay channels $Z^{\prime }\to q\bar{q}$ with the decay width
\begin{eqnarray}
\sum_{\rm color}\Gamma (Z^{\prime}\to q\bar{q})=\frac{g^2m_{Z'}N_c}{48\pi\cos^2\theta_W}(C_V^2+C_A^2)\left(1+\frac{\alpha_s(m_{Z'}^2)}{\pi}\right)\epsilon_Z^2\left( 1-\frac{m_{Z'}^2}{m_Z^2}\right)^{-2},
\end{eqnarray}
where $N_c$ is the number of color and the last two factors of the above equation arises from $Z'-Z$ mass mixing.  The coefficients $C_V$ and $C_A$ correspond to vector and axial-vector contributions to the decay width. For $q=u,c,t$, $(C_V,C_A)=(0.19,0.50)$, while $(C_V,C_A)=(-0.35,-0.50)$ for $q=d,s,b$. We have also included the lowest-order QCD corrections to the decay width. We point out that this approximated $Z^{\prime}$ hadronic decay width is not applicable for $m_{Z'}$ below GeV. For such a low mass regime, the data of $e^+e^-\to {\rm hadrons}$ can be used to determine the vector contributions to $Z^{\prime}$ decay width. On the other hand, the axial vector contributions contain more uncertainties. To avoid these uncertainties, we only consider the mass regime $m_{Z'}\geq 2$ GeV.   
\begin{figure}[htbp]
\centering
\includegraphics[width=0.6\linewidth]{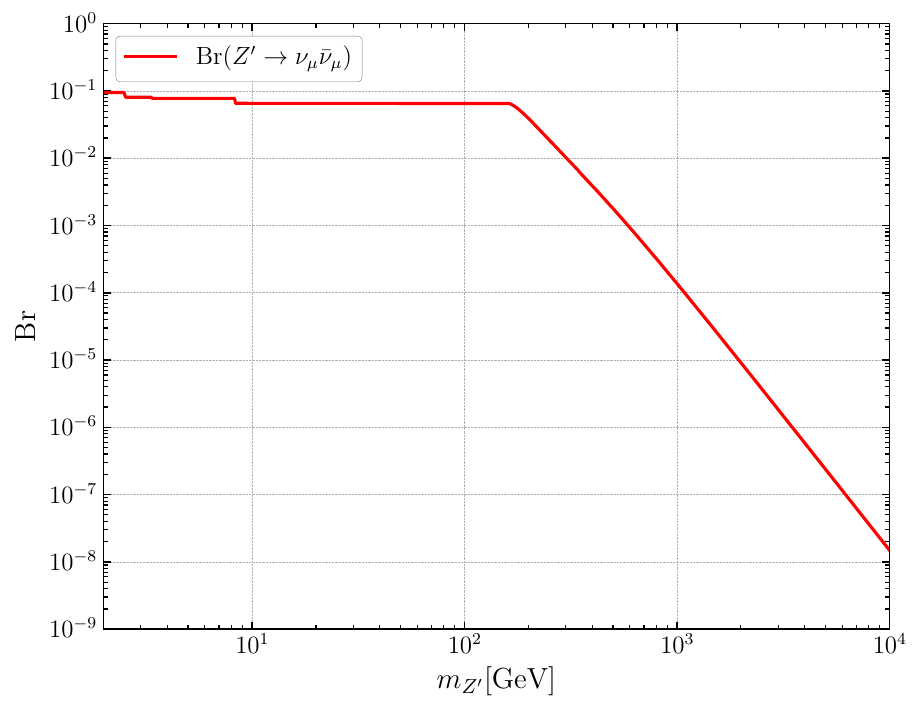}
\caption{Branching ratio for $Z'\to \nu_\mu \bar{\nu_\mu}$.}
\label{fig:nuBr}
\end{figure}

Besides decaying to hadrons, $Z'$ also decays to $W$ boson pair for $m_{Z'}> 2m_W$, and decays to $Z$ and Higgs boson for  $m_{Z'}> m_Z+m_{H}$.  Their decay widths are respectively,
\begin{eqnarray}
\Gamma (Z^{\prime}\to W^+W^-)=\frac{\alpha \cot^2\theta_Wm_{Z'}}{48r_W^2}(1-4r_W)^{3/2}(1+20r_W+12r_W^2) \epsilon_Z^2\left( 1-\frac{m_{Z'}^2}{m_Z^2}\right)^{-2},
\end{eqnarray}
with $r_W=m_W^2/m_{Z'}^2$, and 
\begin{eqnarray}
\Gamma (Z^{\prime}\to Z H)=\frac{m_Z^2 m_{Z'}}{48 \pi v^2} \lambda^{1/2}(1,r_Z,r_H)[\lambda(1,r_Z,r_H)+12r_Z] \epsilon_Z^2\left( 1-\frac{m_{Z'}^2}{m_Z^2}\right)^{-2}, 
\end{eqnarray}
with $r_Z=m_Z^2/m_{Z'}^2$, $r_H=m_H^2/m_{Z'}^2$, $\lambda(a, b, c) \equiv a^2 + b^2 + c^2 - 2ab - 2bc - 2ca$, and $v\equiv 246$ GeV the vacuum expectation value of the electroweak symmetry breaking. 
In Fig.~\ref{fig:nuBr}, we show ${\rm Br}(Z^{\prime}\to \nu_{\mu}\bar{\nu}_{\mu})$ as a function of $m_{Z^{\prime}}$. The branching ratios for $Z^{\prime}$ decaying into other flavors of neutrinos are identical. It is seen that ${\rm Br}(Z^{\prime}\to \nu_{\mu}\bar{\nu}_{\mu})$ is always below $10\%$. The branching ratio decreases as new quark-pair, $W$ boson pair, and $ZH$ channels become kinematically available.  Particularly the branching ratio deceases very quickly after $W^+W^-$ threshold since both $\Gamma (Z^{\prime}\to W^+W^-)/
\Gamma (Z^{\prime}\to q\bar{q})$ and  $\Gamma (Z^{\prime}\to W^+W^-)/
\Gamma (Z^{\prime}\to ZH)$ scale as $m_{Z'}^4$ for $m_{Z'}\gg 2m_W$. This is due to the relatively large decay width of $Z'\to W^+_L W^-_L$. 

\section{The resonance-enhanced thermally averaged DM annihilation rate}
\label{sec:thermal}

In this section, we shall discuss how the resonant mechanism works for enhancing $\langle \sigma v_{\rm rel} \rangle$. For this scenario, we only consider $U(1)_{L_\mu-L_\tau}$ model since the study with dark-$Z$ model would not yield much distinctive result. 

The Breit-Wigner resonant mechanism for enhancing the thermally averaged DM annihilation rate $\langle \sigma v_{\rm rel} \rangle$ was proposed in~\cite{Murayama:2009}. As stated earlier, this enhancement occurs for $2m_\chi$ slightly larger than $m_{Z'}$. As the universe cools from the thermal freeze-out era to the present epoch, the invariant mass of the DM pair is shifted toward  the Breit-Wigner peak of the dark boson, leading to an enhanced 
$\langle \sigma(\chi \bar{\chi}\to Z^{\prime}\to \nu\bar{\nu})v_{\rm rel}\rangle$. For completeness we separate our discussions for $2m_\chi < m_{Z'}$ and $2m_\chi > m_{Z'}$.

For $2m_\chi < m_{Z'}$,  $Z'$ decays to DM, muon, tau, and their associated neutrinos. The DM annihilation cross section is then given by
\begin{equation}
    \sigma (\chi\bar{\chi}\to Z^{\prime}\to f\bar{f}) =\frac{12\pi}{s\;\sqrt{1-4m_\chi^2/s}\;\sqrt{1-4r_\chi^2}} \frac{\gamma_{Z^{\prime}}^2}{(\delta_\chi+r_\chi^2v_{\rm rel}^2)^2+\gamma_{Z^{\prime}}^2} B_iB_f\;,
\label{annihi_suppress}
\end{equation}
where $\gamma_{Z^{\prime}}= \Gamma_{Z^{\prime}}/m_{Z^{\prime}}$, $r_\chi=m_\chi/m_{Z'}$, $\delta_\chi=4 r_\chi^2-1$, $B_i$ and $B_f$ are the branching ratios of $Z^{\prime}\to \chi\bar{\chi}$ and $Z^{\prime}\to f\bar{f}$, respectively, and $\vec{v}_{\rm rel}\equiv \vec{v}_1-\vec{v}_2$, i.e., the relative velocity of the annihilating DM particle.  
By Eqs.~(\ref{eq:br_lep}), (\ref{eq:br_nu}), and (\ref{eq:br_chi}), we have 

\begin{eqnarray}
B_i=\frac{g_\chi^2(1+2r_{\chi}^2)\sqrt{1-4r_\chi^2}}
{g_\chi^2(1+2r_{\chi}^2)\sqrt{1-4r_\chi^2}+g_{Z'}^2\left[1+\sum\limits_{k=\mu,\tau}(1+2r_k^2)\sqrt{1-4r_k^2}\right]}, 
\end{eqnarray}
with $r_k=m_k/m_{Z'}$, and
\begin{eqnarray}
B_f=\frac{g_{Z'}^2(1+2r_f^2)\sqrt{1-4r_f^2}}
{g_\chi^2(1+2r_{\chi}^2)\sqrt{1-4r_\chi^2}+g_{Z'}^2\left[1+\sum\limits_{k=\mu,\tau}(1+2r_k^2)\sqrt{1-4r_k^2}\right]}, 
\end{eqnarray}
for $f=\mu,\tau$. For $f=\nu_\mu$ and $\nu_\tau$, 
\begin{eqnarray}
B_{\nu_\mu}+B_{\nu_\tau}=\frac{g_{Z'}^2}
{g_\chi^2(1+2r_{\chi}^2)\sqrt{1-4r_\chi^2}+g_{Z'}^2\left[1+\sum\limits_{k=\mu,\tau}(1+2r_k^2)\sqrt{1-4r_k^2}\right]}. 
\end{eqnarray}

For $2m_\chi > m_{Z'}$,  $Z'$ can only decay to muon, tau, and their associated neutrinos. The DM annihilation cross section in this case is given by
\begin{equation}
    \sigma (\chi\bar{\chi}\to Z^{\prime}\to f\bar{f})=\frac{12\pi}{s\;\sqrt{1-4m_\chi^2/s}\;\sqrt{1-4r_\chi^2}} \frac{\gamma_{Z^{\prime}}^2}{(\delta_\chi+r_\chi^2v_{\rm rel}^2)^2+\gamma_{Z^{\prime}}^2} B_iB_f\;,
\label{annihi_enhance}
\end{equation}
with
\begin{eqnarray}
B_i=\frac{g_\chi^2\;(1+2r_{\chi}^2)\;\sqrt{1-4r_\chi^2}}
{g_{Z'}^2\left[1+\sum\limits_{k=\mu,\tau}(1+2r_k^2)\sqrt{1-4r_k^2}\right]}, 
\label{eq:bi_enhance}
\end{eqnarray}
and
\begin{eqnarray}
B_f=\frac{g_{Z'}^2(1+2r_f^2)\sqrt{1-4r_f^2}}
{g_{Z'}^2\left[1+\sum\limits_{k=\mu,\tau}(1+2r_k^2)\sqrt{1-4r_k^2}\right]}, 
\end{eqnarray}
for $f=\mu,\tau$. For $f=\nu_\mu$ and $\nu_\tau$, 
\begin{eqnarray}
B_{\nu_\mu}+B_{\nu_\tau}=\frac{g_{Z'}^2}
{g_{Z'}^2\left[1+\sum\limits_{k=\mu,\tau}(1+2r_k^2)\sqrt{1-4r_k^2}\right]}. 
\end{eqnarray}
In Eqs.~(\ref{annihi_enhance}) and (\ref{eq:bi_enhance}), we have seen the appearance of nonphysical factor $\sqrt{1-4r_\chi^2}$ in both the denominator and the numerator. These factors are nonphysical because $r_\chi\equiv m_\chi/m_{Z'}>1/2$. Eq.~(\ref{annihi_enhance}) is an analytic continuation of Eq.~(\ref{annihi_suppress}). These factors cancel in the full expression for $\sigma (\chi\bar{\chi}\to Z^{\prime}\to f\bar{f})$ as they should be. 

In the non-relativistic approximation of DM kinematics, the center of mass energy of DM-pair is given by 
$s \equiv E_{\rm cm}^2 =4m_\chi^2 + m_\chi^2v_{\rm rel}^2$.
In our analysis, we assume a Maxwell-Boltzmann distribution for dark matter velocities:
\begin{equation}
f(\vec{v})=\frac{1}{(\pi v_0^2)^{3/2}}\;e^{-v^2/v_0^2}\;, 
\end{equation}
with 
$v_0=\sqrt{2T/m_\chi}$. At the thermal freeze-out, $v_0=\sqrt{2T_f/m_\chi}\equiv \sqrt{2/x_f}$ with $x_f\simeq 20$.
The thermally-averaged dark matter annihilation rate is then given by~\cite{Gondolo:1990dk,Srednicki:1988ce,Griest:1990kh},
\begin{equation}
    \langle \sigma  v_{\rm rel} \rangle=\sqrt{\frac{2}{\pi}}\int_0^\infty dv_{\rm rel}\;(\sigma  v_{\rm rel})\;  \frac{v_{\rm rel}^2}{v_0^3}\;  e^{-v_{\rm rel}^2/2v_0^2} \;.
    \label{eq:early}
\end{equation}
Here $\sigma  v_{\rm rel}\equiv v_{\rm rel}\sum_f \sigma (\chi\bar{\chi}\to Z'\to f\bar{f})$ is the total annihilation rate summing over all kinematically allowed final states.  
Following the analysis in~\cite{Gondolo:1990dk,Griest:1990kh}, the temperature at the freeze-out satisfies the following relation
\begin{equation}
 x_f =\ln\frac{0.152\; M_{\rm pl} \; m_\chi \; \langle \sigma v_{\rm rel} \rangle }{g_*^{1/2}x_f^{1/2}}\;,
 \label{eq:freeze-out_T}
 \end{equation}
with $x_f\equiv m_\chi/T$ the scaled inverse temperature. 
Here the Planck energy is taken as $M_{\rm pl}=1.22\times 10^{19}$ GeV~\cite{Zyla:2020} and $g_*$ the number of relativistic degrees of freedom at the thermal freeze-out.
The efficiency of DM annihilation right after the freeze-out  is given by the 
integral 
\begin{equation}
J = \int_{x_f}^\infty \frac{\langle \sigma v_{\rm rel} \rangle }{x^2} \; dx \;,
\label{Eq:JIntegral}
\end{equation}
which leads to the present-day DM mass density (adding up contributions from $\chi$ and $\bar\chi$)~\cite{Griest:1990kh,Steigman:2012}
\begin{equation}
  \Omega h^2 = \frac{2 \times 1.07 \times 10^9 \; \rm GeV^{-1}}{J g_*^{1/2}M_{\rm pl}} \;.
  \label{eq:relic}
\end{equation}

Let us begin the analysis with $g_\chi=1$ and $g_{Z'}=10^{-3}$. We note that this value of $g_{Z'}$ is consistent with the constraint given by Fig.~\ref{fig:Zparameters}, particularly the strong constraint by ATLAS~\cite{ATLAS:2024uvu} for $m_{Z'}$
between $10$ and $100$ GeV, which corresponds to a $m_\chi$ between $5$ and $50$ GeV. In principle, $g_\chi$ can be constrained by upper bounds of DM self-interaction strength $\sigma_{\chi\bar{\chi}}/m_\chi$ as discussed in
~\cite{Eckert:2022,Andrade:2020lqq,ODonnell:2025pkw,Yang:2024}. Analytically we obtain $\sigma_{\chi\bar{\chi}}/m_\chi=g_\chi^4 m_\chi/(16\pi^2 m_{Z'}^4)$~\cite{Lin:2023nsm}. With $m_{Z'}\approx 2m_\chi$, we have  $\sigma_{\chi\bar{\chi}}/m_\chi\approx g_\chi^4 /(256\pi^2 m_{\chi}^3)$.
Since we consider $m_\chi\geq 10$ GeV, we have numerically $\sigma_{\chi\bar{\chi}}/m_\chi\leq 8.8\times 10^{-11} g_\chi^4 \ {\rm cm}^2{\rm g}^{-1}$. The right hand side is clearly much lower the bound given in \cite{Eckert:2022,Andrade:2020lqq,ODonnell:2025pkw,Yang:2024}
even by taking $g_\chi=1$.

\begin{figure}[htbp]
    \centering
    \begin{subfigure}{0.48\linewidth}
        \centering
        \includegraphics[width=\linewidth]{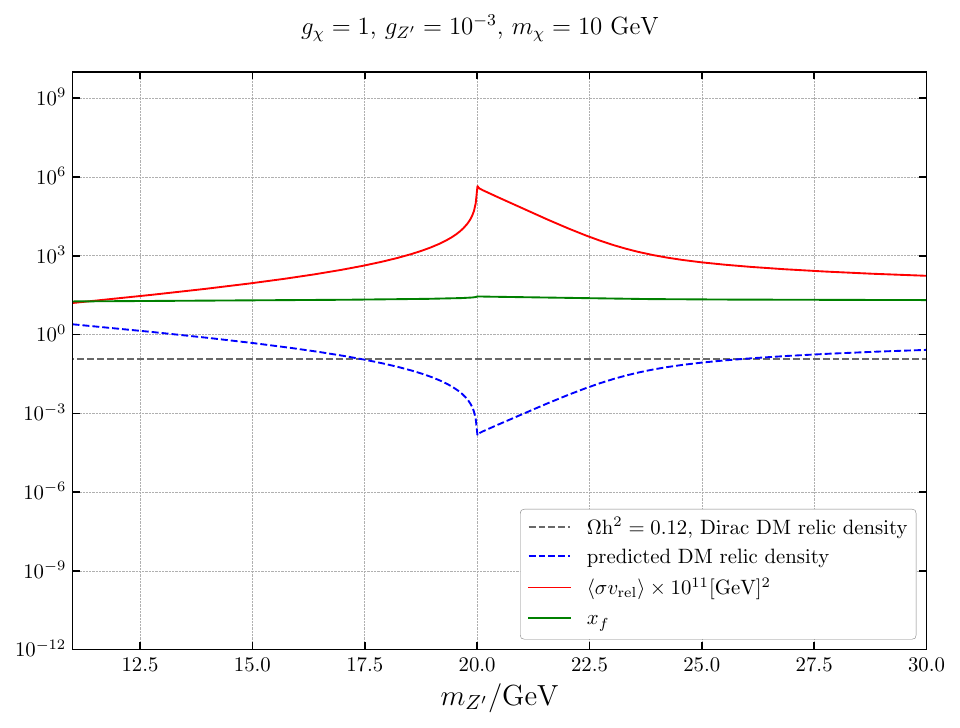}
        \label{fig:gZ0001_X10}
    \end{subfigure}
    \hfill
    \begin{subfigure}{0.48\linewidth}
        \centering
        \includegraphics[width=\linewidth]{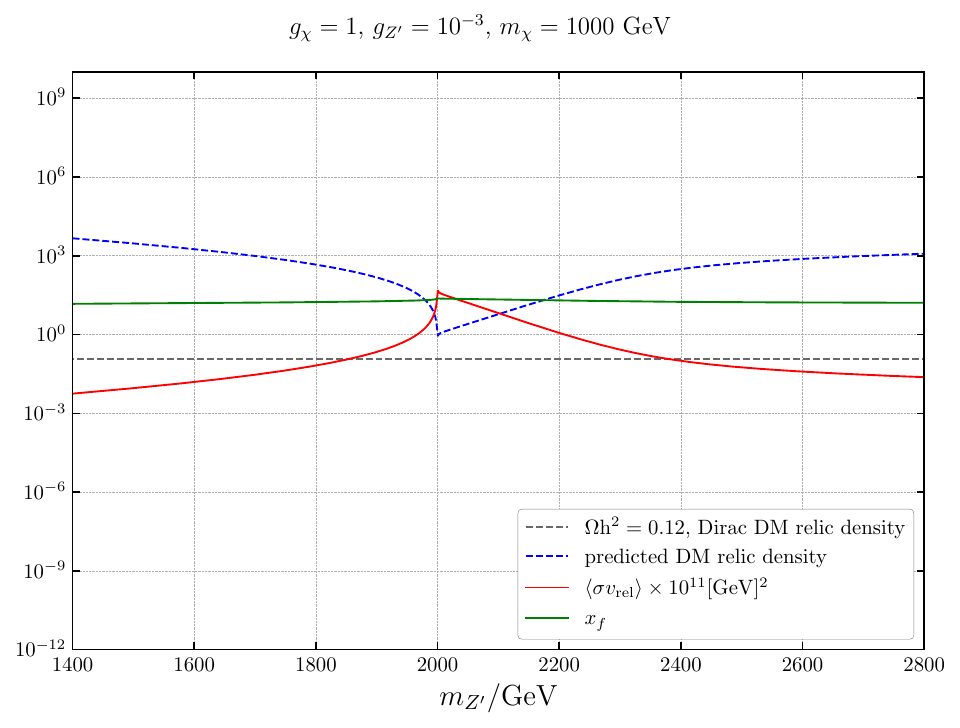}
        \label{fig:gZ0001_X40}
    \end{subfigure}  
    \caption{The predicted DM relic density (blue dashed curve) as a function of $m_{Z'}$ for $g_\chi=1$ and $g_{Z'}=10^{-3}$ with $m_\chi=10$ and $1000$ GeV, respectively, while the corresponding present-epoch $\langle \sigma  v_{\rm rel} \rangle$ is shown in red solid curve. The observed DM relic density $\Omega h^2=0.12$ and the scaled inverse temperature at the freeze-out are shown in dashed black and green solid curves, respectively. }
    \label{fig:gZ0001_allcases}
\end{figure}

\begin{figure}[H]
	\centering
	\includegraphics[width=0.6\linewidth]{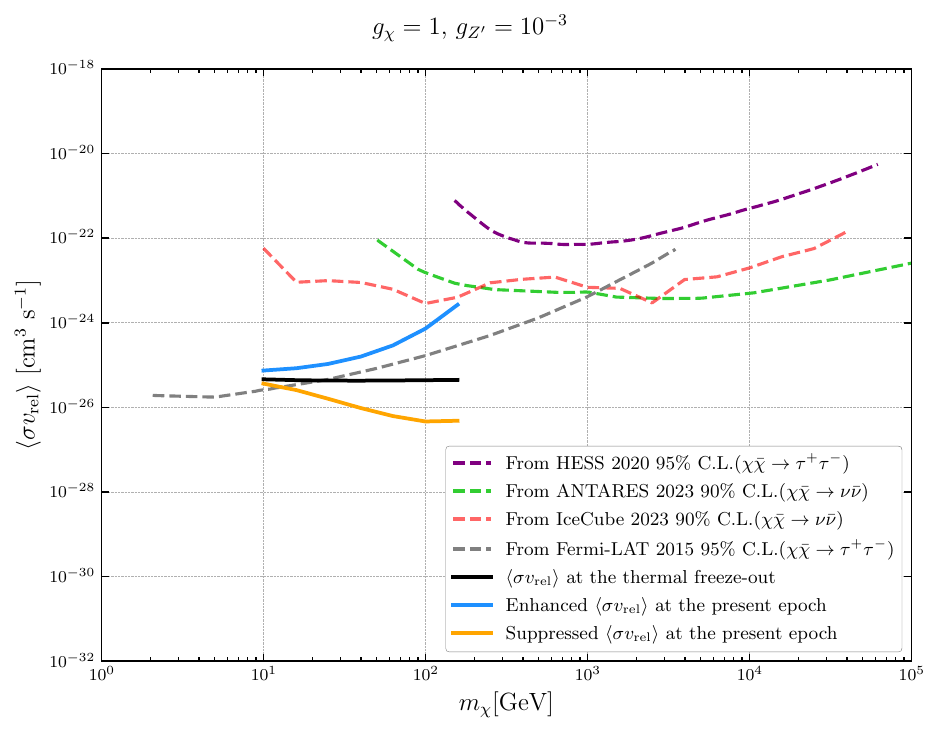}
	\caption{The thermally averaged DM annihilation rate
	$\langle \sigma v_{\rm rel} \rangle$ in the present epoch for $g_\chi=1$ and $g_{Z'} = 10^{-3}$ is given by the blue solid curve for $\delta_\chi > 0$ and the orange solid curve for $\delta_\chi < 0$. The annihilation rate at the thermal freeze-out is given by the black solid curve. The 90\% C.L. upper limits on $\langle \sigma v_{\rm rel} \rangle$ are given by red dashed and green dashed curves using the search for $\chi\bar{\chi}\to \nu \bar{\nu}$ annihilation in the galactic halo by IceCube and ANTARES, respectively. Also shown are 95\% C.L. upper limits by Fermi–LAT (gray dashed curve) and HESS (purple dashed curve) by analyzing gamma-ray flux from  $\chi\bar{\chi} \to \tau^+\tau^-$ annihilation channel.}
	\label{fig:sigv_gX1gZ0001}
\end{figure}

It is seen  from Eqs.~(\ref{eq:relic}), (\ref{Eq:JIntegral}) and (\ref{eq:early}) that the observation $\Omega h^2 = 0.12$~\cite{Zyla:2020} yields a prediction on $\langle \sigma  v_{\rm rel} \rangle$ (with $v_0=220$ km/s) at the present epoch, which is given in Fig.~\ref{fig:gZ0001_allcases}. The two panels in this figure present predictions on $\langle \sigma  v_{\rm rel} \rangle$ for $m_\chi=10$ and $1000$ GeV, respectively. These $m_\chi$ values are part of those analyzed by IceCube and ANTARES, which will be shown in Fig.~\ref{fig:sigv_gX1gZ0001}.  

The interception between black and blue dashed curves give the value of $m_{Z'}$ for a given $m_\chi$ so that a correct DM relic density $\Omega h^2=0.12$ is ensured. Our approach follows the analysis in~\cite{Drees:2021rsg} which discusses DM and dark boson in the MeV mass range. 
The above-mentioned interceptions occur for $m_\chi=10$ GeV 
while no interception is found for $m_\chi=1000$ GeV. For the latter, 
the factor $1/s\equiv  1/(4m_\chi^2+m_\chi^2v_{\rm rel}^2)$ in Eq.~(\ref{annihi_enhance}) is very suppressed so that there exists no corresponding $\delta_\chi$ (no matter how small it is) to produce the required $\langle \sigma v_{\rm rel} \rangle$ for the condition $\Omega h^2=0.12$. 

At the thermal freeze-out, $\langle \sigma v_{\rm rel} \rangle$ ranges from $ 4.3 \times 10^{-26} \rm cm^3s^{-1}$ to $ 4.6 \times 10^{-26} \rm cm^3s^{-1}$ in our considered DM mass range for the case of Dirac DM. In Fig.~\ref {fig:sigv_gX1gZ0001}, the result of $\langle \sigma v_{\rm rel} \rangle$ at the thermal freeze-out is shown by the solid black curve, while those at the present epoch are shown by the solid blue curve for $2m_\chi > m_{Z'}$ ($\delta_\chi >0$), and the solid orange curve for $2m_\chi < m_{Z'}$ ($\delta_\chi<0$). The $90\%~\mathrm{C.L.}$ upper limits on $\langle \sigma v_{\rm rel} \rangle$  are given by red dashed and green dashed curves using the search for $\chi\bar{\chi}\to \nu \bar{\nu}$ annihilation in the galactic halo
by IceCube~\cite{Abbasi:2023} and ANTARES~\cite{Gozzini:2023nka}, respectively, with an appropriate scaling factor specific for $U(1)_{L_\mu-L_\tau}$ model. We should point out that IceCube and ANTARES assume ${\rm Br}(\chi\bar{\chi}\to \sum_i \nu_i\bar{\nu}_i)=100\%$ for analyzing $\chi\bar{\chi}\to \nu\bar{\nu}$ annihilation channel. The former analyzes each flavor of final-state neutrinos and presents the flavor-averaged constraint, which is equivalent to 
the latter of assuming a democratic flavor composition at the source.  The democratic flavor composition at the source naturally leads to the same flavor composition at the detector due to unitarity.   For $U(1)_{L_\mu-L_\tau}$ model, 
there is an equal flux of $\nu_{\mu}$ and $\nu_\tau$ at the source while $\nu_e$ flux is absent. This results in the flux fraction $(f_{\nu_e},f_{\nu_\mu},f_{\nu_\tau})=(0.23,0.41,0.36)$ at the terrestrial detector
due to the flavor transition matrix, Eq.~(\ref{eq:flavor_transition}), which differs slightly from democratic flavor composition. 
In this work, we will not consider such a difference in flavor composition since the constraints on $\langle \sigma v_{\rm rel} \rangle$ by track (sensitive to $\nu_\mu$) and cascade (sensitive to $\nu_e$ and $\nu_\tau$) events are not presented individually in these experiments.  Given  ${\rm Br}(\chi\bar{\chi}\to \nu_\mu\bar{\nu}_\mu +\nu_\tau\bar{\nu}_\tau)= 1/3$
for $m_\chi \gg m_\mu,m_\tau$, the limits on $\langle \sigma v_{\rm rel} \rangle$ obtained by IceCube and ANTARES should be scaled up by a factor of 3 for corresponding limits applicable to $U(1)_{L_\mu-L_\tau}$ model. 

Finally, the gamma-ray constraints from Fermi-LAT~\cite{Ackermann:2015} and HESS~\cite{Abdallah:2020} from analyzing $\chi\bar{\chi} \to \tau^+\tau^-$ annihilation channel are shown by gray and purple dashed curves, respectively. 
These constraints also include the scaling factor of $3$  for $U(1)_{L_\mu-L_\tau}$ model since ${\rm Br}(Z'\to \tau^+\tau^-)=1/3$.
One can see that IceCube and ANTARES give stronger constraints on $\langle \sigma v_{\rm rel} \rangle$ than Fermi-LAT does for $m_\chi > 1$ TeV while it is the converse for $m_\chi$ below TeV. 
For theoretical predictions to $\langle \sigma v_{\rm rel} \rangle$, it is seen that the thermal freeze-out mechanism only works for a small $m_\chi$ range, i.e., $m_\chi \leq 200$ GeV.  The lower limit for 
$m_\chi$ is set by IceCube energy threshold at $10$ GeV. The enhancement factor ($Ef$) for the 
$\delta_\chi>0$ scenario has been estimated, $Ef={\rm max}[\delta_\chi,\gamma_{Z'}]^{-1}/\mathcal{O}(10)$~\cite{Murayama:2009}. This formula will be useful for our discussions later. For  $10
\leq m_\chi/{\rm GeV} \leq 200$, IceCube and ANTARES are not yet able to probe the enhanced $\langle \sigma v_{\rm rel} \rangle$, while Fermi-LAT disfavors $\delta_\chi>0$ scenario 
for the same DM mass range.  

\vspace{-0.3cm}

\begin{figure}[H]
\centering
    \begin{subfigure}{0.48\linewidth}
        \centering
        \includegraphics[width=\linewidth]{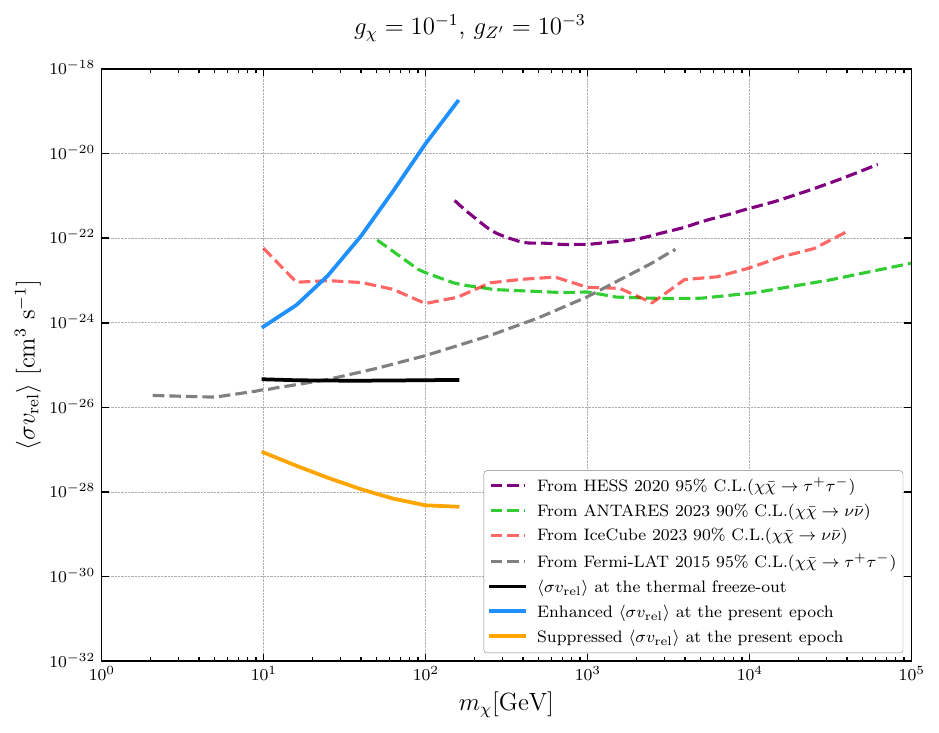} 
        \label{fig:sigv_gX01_gZ0001}
    \end{subfigure}
    \hfill
    \begin{subfigure}{0.48\linewidth}
        \centering
        \includegraphics[width=\linewidth]{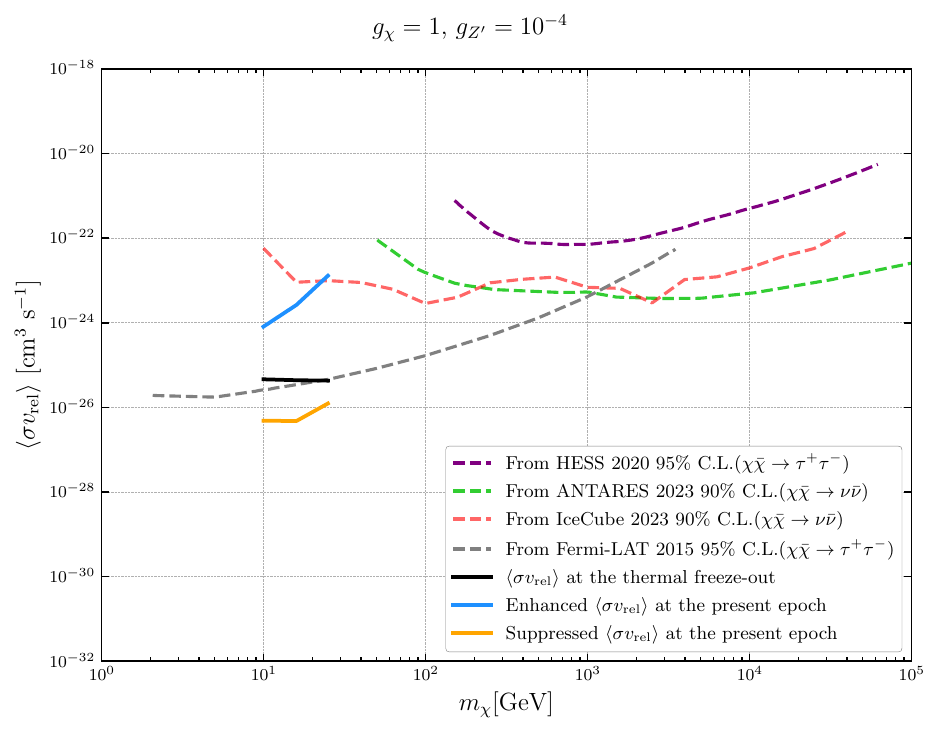}
        \label{fig:sigv_gX1_gZ00001}
    \end{subfigure}
    \caption{Same as Fig.~\ref{fig:gZ0001_allcases}, with $g_\chi = 10^{-1}$ and $g_{Z'} = 10^{-3}$ for the left panel, and $g_\chi = 1$ and $g_{Z'} = 10^{-4}$ for the right panel.}
\label{fig:sigv_gX01gZ0001_and_gX1gZ00001}
\end{figure}

\vspace{-0.3cm}

\begin{figure}[H]
	\centering
	\includegraphics[width=0.6\linewidth]{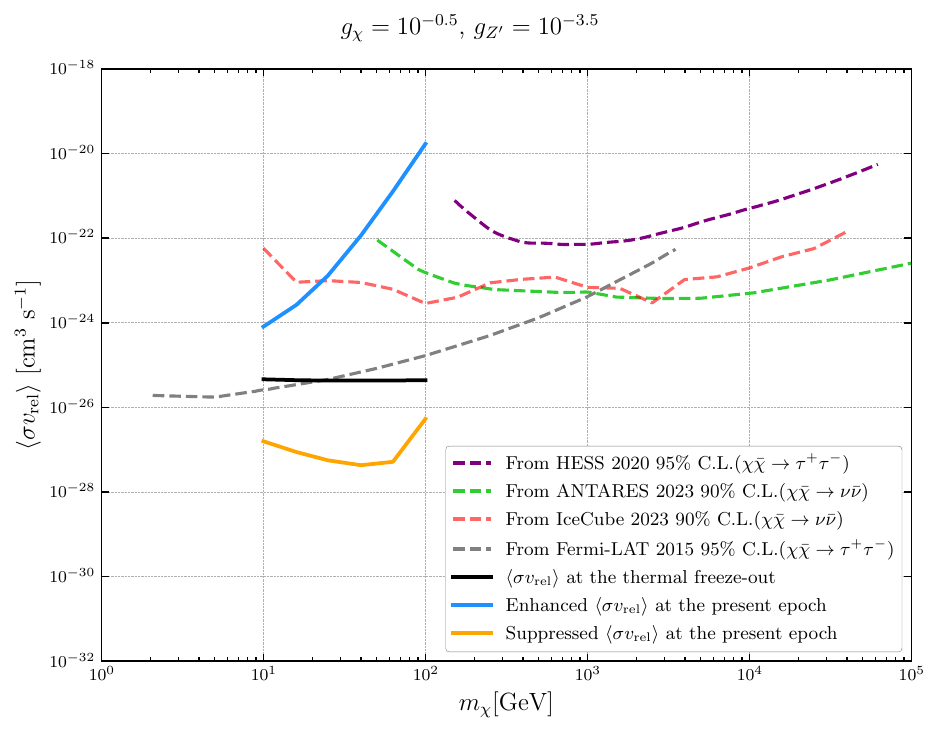}
	\caption{Same as Fig.~\ref{fig:gZ0001_allcases} for 
	$g_\chi =10^{-0.5}$ and $g_{Z'} = 10^{-3.5}$.}
	\label{fig:sigv_gXm05gZm3p5}
\end{figure}

In Figs.~\ref{fig:sigv_gX01gZ0001_and_gX1gZ00001} and~\ref{fig:sigv_gXm05gZm3p5}, we show  $\langle \sigma v_{\rm rel} \rangle$ at the thermal freeze-out and the present epoch for various combinations of $g_{\chi}$ and $g_{Z'}$ while keeping
$g_\chi \cdot g_{Z'}=10^{-4}$. The left panel of Fig.~\ref{fig:sigv_gX01gZ0001_and_gX1gZ00001} presents results for $g_\chi = 10^{-1}$ and $g_{Z'} = 10^{-3}$ while the right panel shows $g_\chi = 1$ and $g_{Z'} = 10^{-4}$.  
Fig.~\ref{fig:sigv_gXm05gZm3p5} presents results for $g_\chi =10^{-0.5}$ and $g_{Z'} = 10^{-3.5}$. Comparing these scenarios, we observe that a greater $g_{Z'}$ enables the thermal freeze-out mechanism 
to work for a wider $m_\chi$ range. As stated before, to maintain $\langle \sigma v_{\rm rel} \rangle$ roughly at the same value as the invariant mass $s$ increases, $\delta_\chi$ needs to decrease accordingly. On the other hand, the change in $\delta_\chi$
can no longer affect   $\langle \sigma v_{\rm rel} \rangle$ when $\delta_\chi\leq \gamma_{Z'} \ (\propto g_{Z'}^2)$. A greater $\gamma_{Z'}$ (as a consequence of a larger $g_{Z'}$) allows for more room to tune $\delta_{\chi}$. It is seen that IceCube and ANTARES
are capable of constraining $U(1)_{L_\mu-L_\tau}$ model for at least part of the $m_\chi$ range for $(g_\chi,g_{Z'})=(10^{-1}, 10^{-3})$ and $(10^{-0.5},10^{-3.5})$, respectively. On the other hand, Fermi-LAT disfavors  $U(1)_{L_\mu-L_\tau}$ with $\delta_\chi>0$ for all combinations of $g_\chi$ and
$g_{Z'}$, and the entire $m_\chi$ range in which the thermal freeze-out mechanism works. 

We point out that the values of $Ef$ at $m_\chi=10$ GeV are identical among three different combinations of $g_\chi$ and $g_{Z'}$ with $g_\chi\cdot g_{Z'}=10^{-4}$. Clearly, at this DM mass, $\delta_\chi$ 
determines the enhancement factor $Ef$ rather than $\gamma_{Z'}$.  We observe that the enhancement factor $Ef$ at the same $m_\chi$ is significantly reduced for $g_\chi\cdot g_{Z'}=10^{-3}$.
It is understood that, for $m_\chi=10$ GeV, the product $g_{\chi}^2\cdot g_{Z'}^2\cdot \delta_\chi^{-2}$ determines $\langle \sigma v_{\rm rel} \rangle$ at the thermal freeze-out, where the first two factors come from the interaction vertices in $\chi\bar{\chi}\to Z'\to f\bar{f}$ while $ \delta_\chi^{-2}$ is the $Z'$ propagator contribution. Let us denote $\delta_\chi$ for $g_\chi\cdot g_{Z'}=10^{-4}$ as   
$\delta_\chi^{(4)}$ and   $\delta_\chi$ for $g_\chi\cdot g_{Z'}=10^{-3}$ as $\delta_\chi^{(3)}$. It is easy to show  $\delta_\chi^{(3)}=10\cdot \delta_\chi^{(4)}$. This implies that the $Ef$ factor with $g_\chi\cdot g_{Z'}=10^{-4}$ is about $10$ times bigger than the case with $g_\chi\cdot g_{Z'}=10^{-3}$. This result is consistent with comparing $Ef$ in Figs.~\ref{fig:sigv_gX01gZ0001_and_gX1gZ00001} and~\ref{fig:sigv_gXm05gZm3p5} with that in Fig~\ref{fig:sigv_gX1gZ0001}.


\section{Sommerfeld-Enhanced Dark Matter Annihilation}
\label{sec:Somerfeld}
In the previous section, we discuss the resonance-enhanced DM annihilation rate in which $2m_\chi\approx m_{Z'}$. 
In this section, we focus on the scenario $m_\chi \gg m_{Z'}$. The hierarchy between $m_\chi$ and $m_{Z'}$ is crucial for the Sommerfeld enhancement as we shall see later. 

For the current kinematics, neutrinos can be produced by both $s$-channel process 
$\chi\bar{\chi}\to Z'\to \nu_i\bar{\nu}_i$ and $t/u$-channel process $\chi\bar{\chi}\to Z' Z'$ (see diagrams below) with at least one of the $Z'$ decaying to a pair of neutrinos. The spectrum of these neutrinos is discussed in Appendix A. 

\begin{figure}[htbp]
\centering
\includegraphics[width=0.7\linewidth]{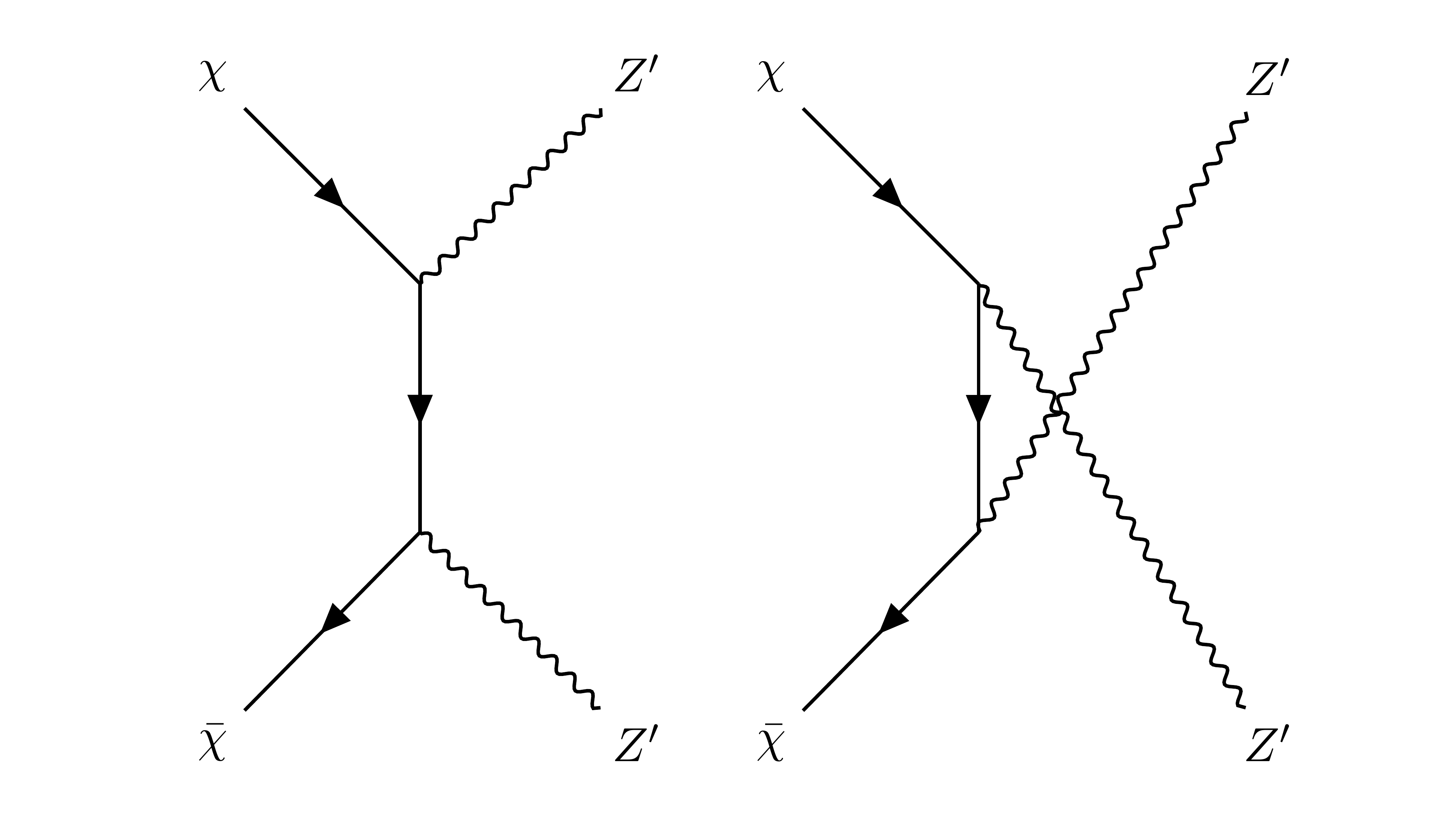}
\label{fig:DMZZ}
\end{figure}

It is instructive to compare annihilation cross sections of $s$-channel and $t/u$-channel processes. For the $s$-channel process with $m_\chi\gg m_{Z'}$, we find
\begin{equation}
 \sigma(\chi\bar{\chi}\to Z'\to \nu_i\bar{\nu}_i)=\frac{g_{Z'}^2g_\chi^2}{16\pi v_{\rm rel}}\left(\frac{1}{m_\chi^2}\right),  
\label{eq:s-channel}
\end{equation}
with $v_{\rm rel}$ the relative velocity of the annihilating DMs. On the other hand, the cross section for the $t/u$ channel annihilation $\chi\bar{\chi}\to Z'Z'$ is given by
\begin{equation}
 \sigma(\chi\bar{\chi}\to Z'Z')=\frac{g_\chi^4}{16\pi v_{\rm rel}}\left(\frac{1}{m_\chi^2}\right).  
\label{eq:t/u-channel}
\end{equation}
Since both channels contribute to the DM annihilation rate, the total annihilation rate is expressed as $\langle \sigma_T v_{\rm rel} \rangle$ with $\sigma_T=\sigma(\chi\bar{\chi}\to Z'Z')+\sum_f \sigma (\chi\bar{\chi}\to f\bar{f})$, which yields the observed thermal relic density $\Omega h^2=0.12$.
For simplicity, we may assume $g_\chi \gg g_{Z'}$ so that $\sigma_T$ is mainly contributed by $\sigma(\chi\bar{\chi}\to Z'Z')$. Such an assumption is partially supported by constraints on $g_{Z'}$ summarized in Fig.~\ref{fig:Zparameters}.  
Due to ATLAS measurement on $W\to 3\mu+\nu_{\mu}$ and other constraints for smaller $m_{Z'}$, $g_{Z'}$ is smaller than $10^{-2}$ for $m_{Z'}\leq 40$ GeV. Taking $g_\chi=g_{Z'}=10^{-2}$, we find $\langle v_{\rm rel}\sigma (\chi\bar{\chi}\to \sum_f f\bar{f})\rangle =1.4\times 10^{-26}({\rm GeV}/m_\chi)^2 {\rm cm}^3/{\rm s}$, where we have summed up neutrino and lepton final states that couple to $Z'$ boson (assuming $m_\chi > m_{Z'}$). For the first IceCube data point with $m_\chi=10$ GeV, it is found that $\langle v_{\rm rel}\sigma (\chi\bar{\chi}\to \sum_f f\bar{f})\rangle =1.4\times 10^{-28} {\rm cm}^3/{\rm s}$, which is only $0.3\%$ of the value required for producing $\Omega h^2=0.12$. Adding the contribution from $\chi\bar{\chi}\to Z'Z'$ with $g_\chi=g_{Z'}=10^{-2}$ only makes $\langle v_{\rm rel}\sigma_T\rangle$ $0.35\%$ of the required DM annihilation rate at the thermal freeze-out. The insufficiency of $\langle v_{\rm rel}\sigma_T\rangle$ with $g_\chi=g_{Z'}$ is even more apparent for a heavier DM. It is therefore reasonable to consider the hierarchy $g_\chi\gg g_{Z'}$.  
We note that $g_{Z'}$ can be greater than $10^{-2}$ with $m_{Z'} > 40$ GeV so that the hierarchy of $g_\chi$ and $g_{Z'}$ becomes uncertain. Nevertheless, it is reasonable to assume the hierarchy $g_\chi\gg g_{Z'}$ for the entire range of $m_{Z'}$.   

The exact form of $\chi\bar{\chi}\to Z'Z'$ as a function of the invariant mass $s$ is given by
\begin{align}
\sigma(s)& = \frac{4\pi\alpha_\chi^2}{s(s-4m_\chi^2)}
            \left[
            -\frac{\sqrt{(s-4m_{Z'}^2)(s-4m_\chi^2)}\,(4m_\chi^4+2m_{Z'}^4+m_\chi^2 s)}{2[m_{Z'}^4+m_\chi^2(s-4m_{Z'}^2)]}\right. \nonumber 
        \\& 
            \left.
            +\frac{[-8m_\chi^4+4m_{Z'}^4+s^2+4m_\chi^2(s-2m_{Z'}^2)]\,\log\left(f(m^2_{Z'},m^2_\chi,s)\right)}{\,4m_{Z'}^2-2s}
            \right]\;,
\end{align}
with
\begin{align}
f(m^2_{Z'},m^2_\chi,s)=\frac{\left(2m_{Z'}^2-s+\sqrt{(s-4m_\chi^2)(s-4m_{Z'}^2)}\,\right)}{\left(2m_{Z'}^2-s-\sqrt{(s-4m_\chi^2)(s-4m_{Z'}^2)}\, \right)}.
\end{align}
At the time of thermal freeze-out, the relative velocity $v_{\rm rel}$ of annihilating DM is significantly higher than at the present epoch. The most probable value of  $v_{\text{rel}}$ at that time is $\sqrt{4/x_f}\simeq 0.45 $~\cite{JFeng1:2010,JFeng2:2010,Gondolo:1990dk} (note that the weighting by the flux $F\propto v_{\rm rel}$ and the weighting by the annihilation cross section $\sigma \propto v_{\rm rel}^{-1}$ cancel each other). It will be clear later that the Sommerfeld enhancement factor, denoted by $S$, approaches unity in this regime.

\begin{figure}[htbp]
    \centering
    
    \begin{subfigure}{0.4\linewidth}
        \includegraphics[width=\linewidth]{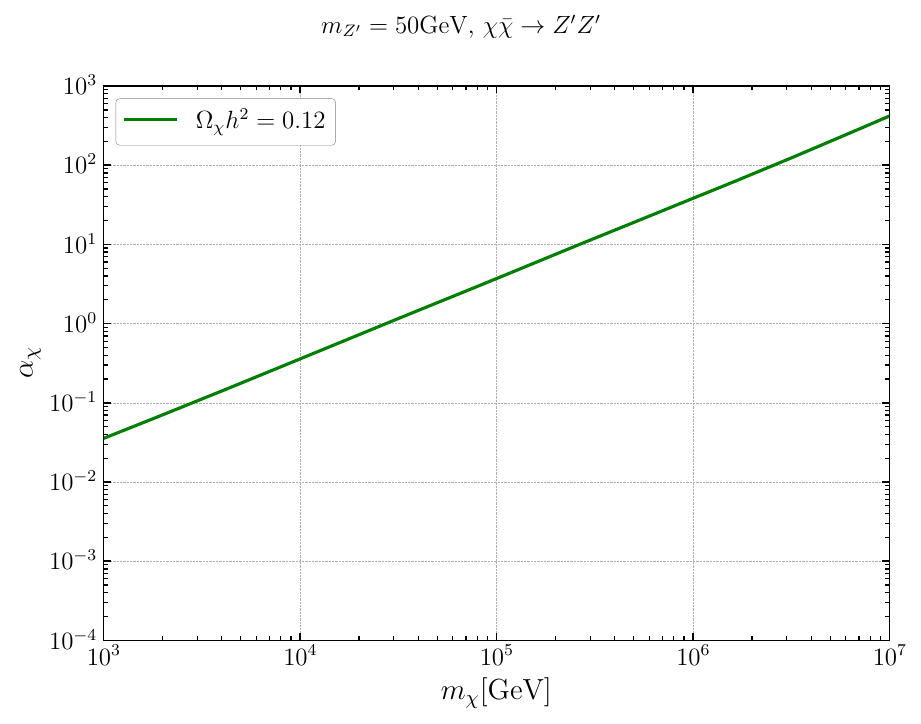}
        \label{fig:aX_mZ50}
    \end{subfigure}
    \begin{subfigure}{0.4\linewidth}
        \includegraphics[width=\linewidth]{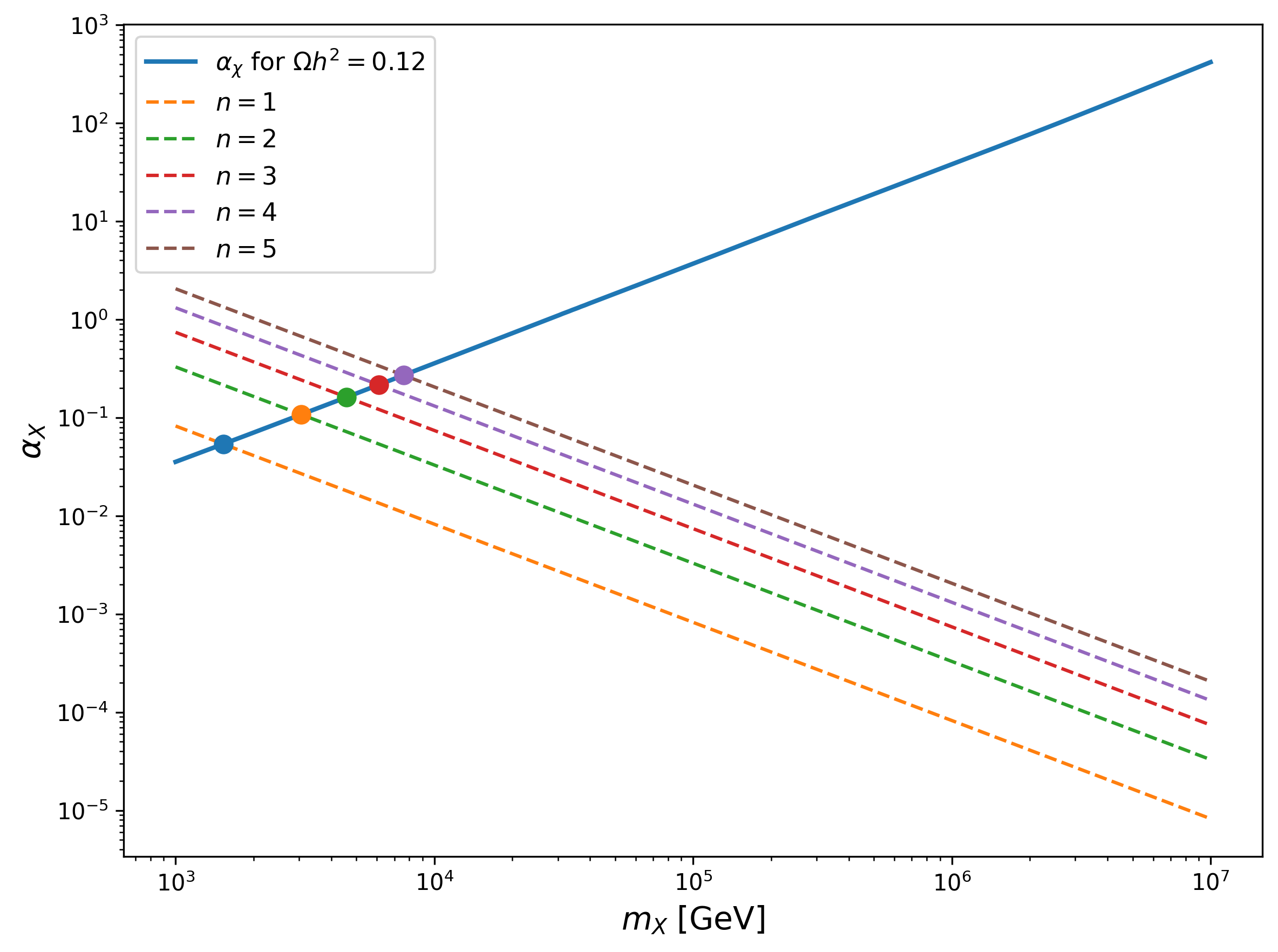}
        \label{fig:aX_mZ50_point}
    \end{subfigure}
    
    \begin{subfigure}{0.4\linewidth}
        \includegraphics[width=\linewidth]{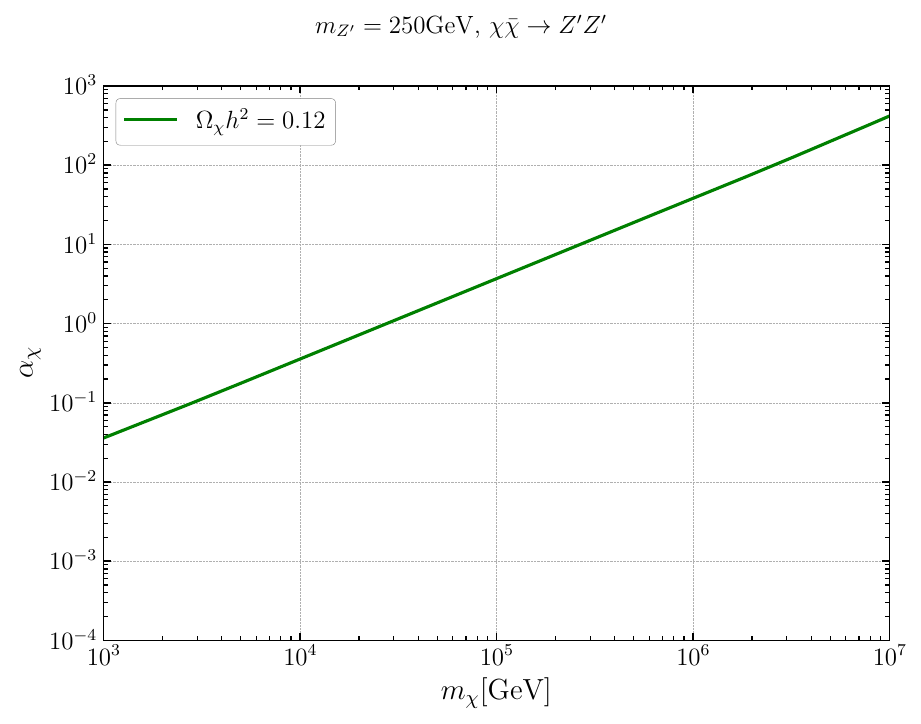}
        \label{fig:aX_250}
    \end{subfigure}
    \begin{subfigure}{0.4\linewidth}
        \includegraphics[width=\linewidth]{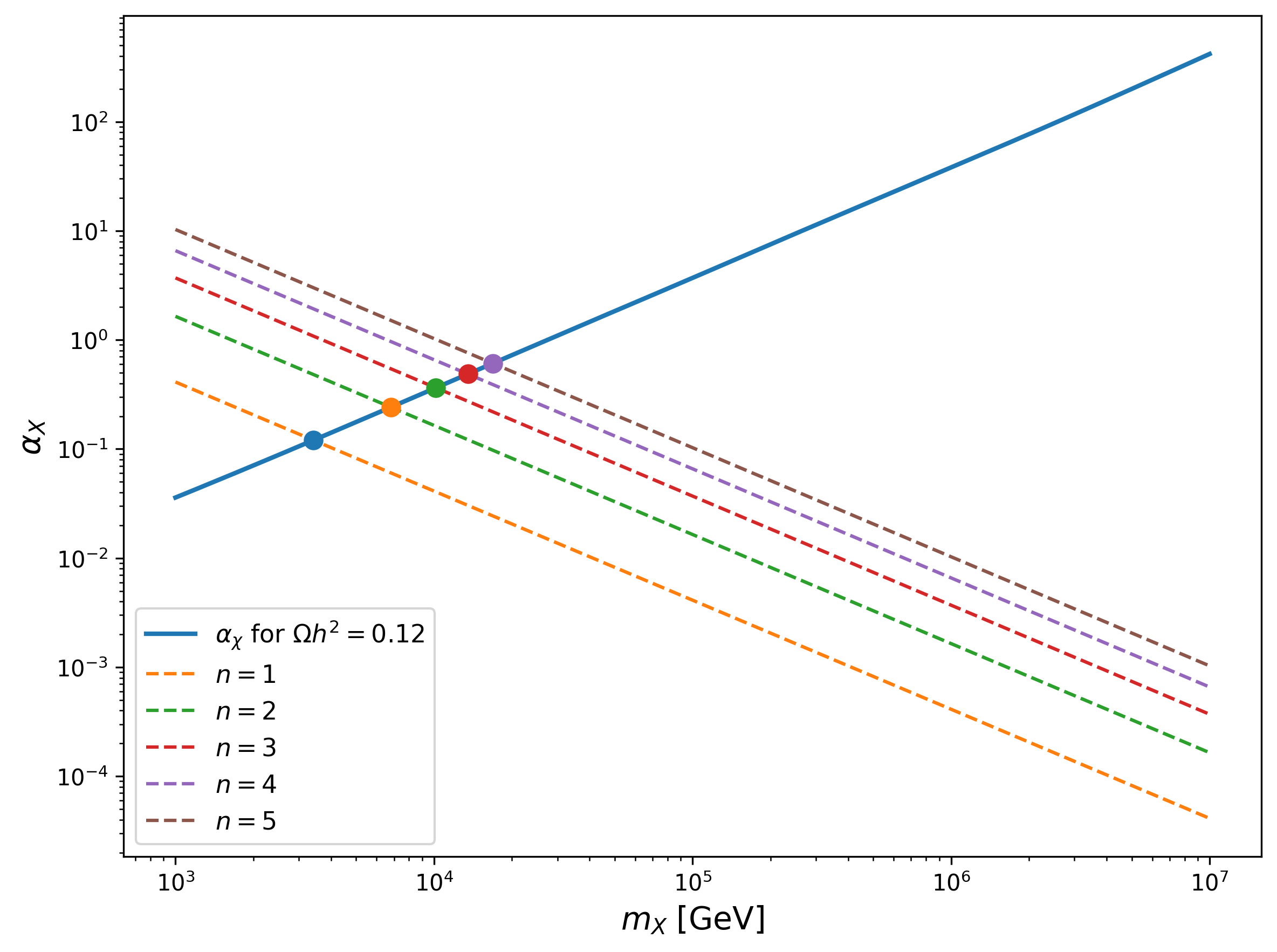}
        \label{fig:aX_mZ250_point}
    \end{subfigure}
    
    \begin{subfigure}{0.4\linewidth}
        \includegraphics[width=\linewidth]{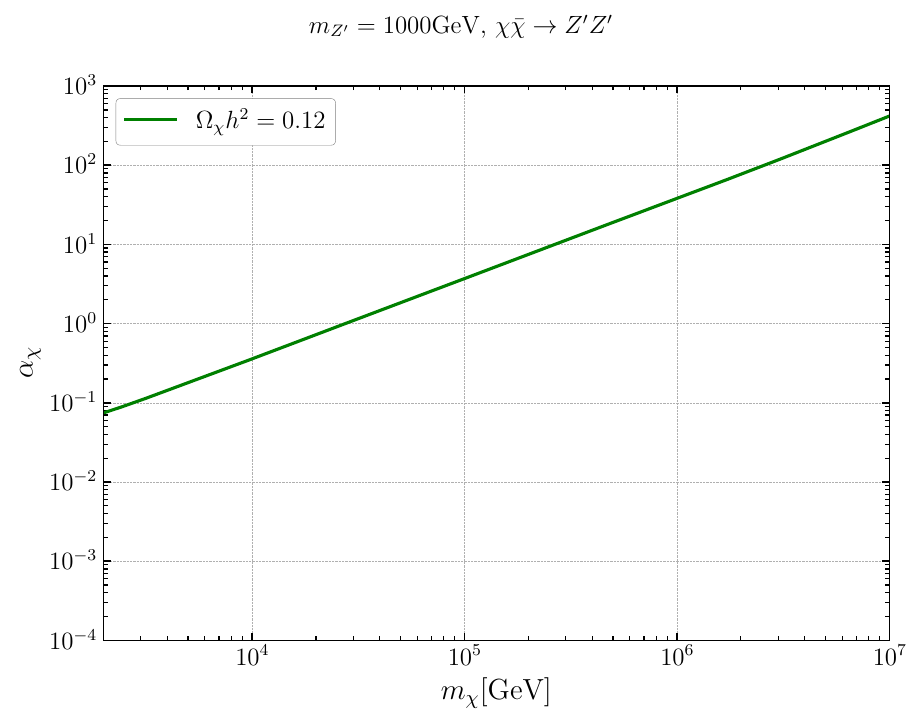}
        \label{fig:aX_mZ1TeV}
    \end{subfigure}
    \begin{subfigure}{0.4\linewidth}
        \includegraphics[width=\linewidth]{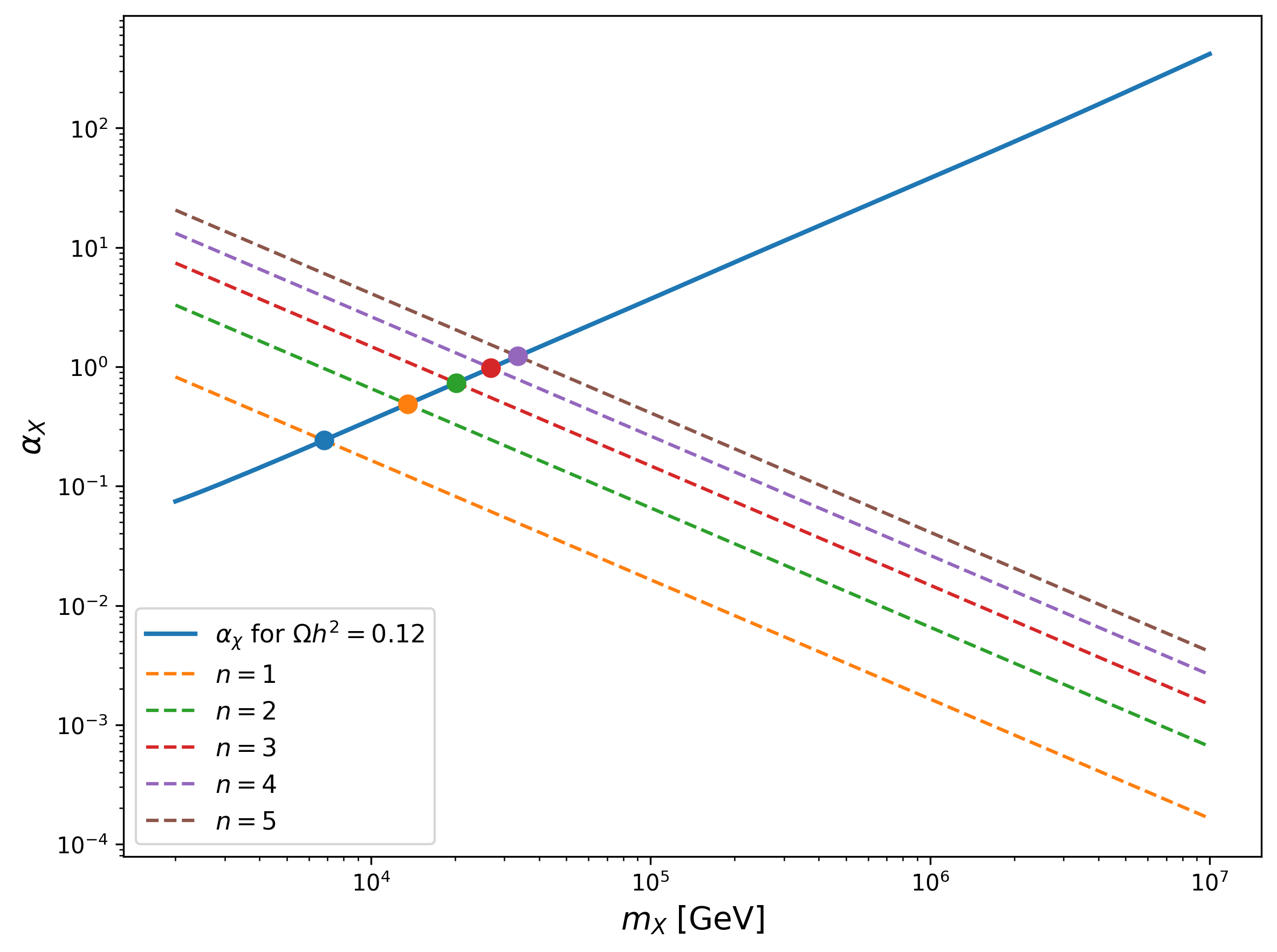}
        \label{fig:aX_mZ1TeV_point}
    \end{subfigure}
    
    \caption{Left panels: the $\alpha_\chi$ value determined by the thermal relic abundance $\Omega h^2=0.12$ as a function of $m_\chi$ for $m_{Z'} = 50, \, 250$, and $1000 \,\rm GeV$, respectively. Right panels: resonance conditions $m_{Z'}/m_\chi = 6\alpha_\chi/\pi^2 n^2$ for $m_{Z'} = 50, \, 250$, and $1000 \,\rm GeV$, respectively.}
    \label{fig:all_mZ_mX}
\end{figure}

The thermally averaged DM annihilation rate is given by~\cite{Gondolo:1990dk}
\begin{equation}
\langle \sigma v_{\rm rel} \rangle=
\frac{1}{8 m_\chi^4 T \,K_2^2(m_\chi/T)}
\int_{4 m_\chi^2}^\infty \!\! ds \;\sigma(s)\, \sqrt{s}\,(s - 4m_\chi^2)\,K_1\!\left(\tfrac{\sqrt{s}}{T}\right)\, S \, ,
\label{eq:thermal_annihilation}
\end{equation}
where $K_n$ is modified Bessel functions of order $n$, and $S$ is the Sommerfeld enhancement factor just mentioned.  We then impose the relic abundance requirement $\Omega h^2=0.12$ ~\cite{Zyla:2020} with $x_f\equiv m_\chi/T_f$ the solution of Eq.~(\ref{eq:freeze-out_T}) to fix the corresponding coupling strength $\alpha_\chi$.  The left panels of Fig.~\ref{fig:all_mZ_mX} show the $\alpha_\chi$ value as a function of $m_\chi$ for $m_{Z'}=50, \, 250$, and $1000$ GeV, respectively. These values of $m_{Z'}$ were taken in the analysis by ANTARES~\cite{ANTARES:2022aoa}. It is useful to derive the approximated form of $\alpha_{\chi}$ as a function of $m_\chi$ in the limit $m_\chi\gg m_{Z'}$. From Eq.~(\ref{eq:t/u-channel}), we have $\langle \sigma v_{\rm rel}\rangle=\pi\alpha_\chi^2/m_\chi^2$ in this limit. Since $\langle \sigma v_{\rm rel}\rangle$ at the thermal freeze-out is approximately $4.2\times 10^{-9}({\rm GeV})^{-2}$ (corresponding to $5.0\times 10^{-26}{\rm cm}^3/{\rm s}$) for the considered $m_\chi$ range in~\cite{ANTARES:2022aoa}, we obtain the parameterization $\alpha_\chi(m_\chi)=3.6\times 10^{-2}(m_\chi/{\rm TeV})$ for $m_\chi\gg m_{Z'}$. It is easy to see that the coupling strength  $\alpha_\chi$ becomes unity for $m_\chi=28$ TeV. Beyond this DM mass, $\alpha_\chi >1$ and the perturbative approach is no longer applicable. 

For the present epoch, the analytic approximation for Sommerfeld enhancement factor $S$ is given by
~\cite{Cassel:2010, Slatyer:2010}
\begin{eqnarray}
    S=\frac{\pi}{a}\frac{\sinh{(2\pi ac)}}{\cosh{(2\pi ac)}-\cos{(2\pi\sqrt{c-(ac)^2}})}\;,
\label{eq:sommerfeld}
\end{eqnarray}
with $a=v_{\rm rel}/2\alpha_\chi$, $b=(\alpha_\chi m_\chi)/m_{Z'}$, and $c=6b/\pi^2$. In the limit $v_{\rm rel}/\alpha_{\chi}\ll m_{Z'}/(\alpha_{\chi}m_\chi)$, the factor $S$ is sharply peaked at the resonance points specified by~\cite{JFeng1:2010,JFeng2:2010}
\begin{equation}
\frac{m_{Z'}}{m_\chi} = \frac{6\alpha_\chi}{\pi^2 n^2}, 
\label{Eq:resonance_pt}
\end{equation}
with $n$ a positive integer. For a given $m_{Z'}$ and a fixed $n$, the resonance condition amounts to equations of the form $\alpha_\chi m_\chi=(\pi^2n^2m_{Z'})/6$.  Solutions to these equations are given by linear curves in logarithmic scales as shown by the right panels of Fig.~\ref{fig:all_mZ_mX}. The interception between the $\alpha_\chi$ curve and any of these resonance-condition curves gives the value of $m_\chi$ where the resonance occurs.  One can estimate these $m_\chi$ values by substituting the parameterization $\alpha_\chi(m_\chi)=3.6\times 10^{-2}(m_\chi/{\rm TeV})$ into Eq.~(\ref{Eq:resonance_pt}), which yields $m_\chi/{\rm TeV}=1.5 n$, $3.4n$, and $6.8n$ for $m_{Z'}=50$, $250$, and $1000$ GeV, respectively. 

\begin{figure}[H]
	\centering
	\includegraphics[width=0.6\linewidth]{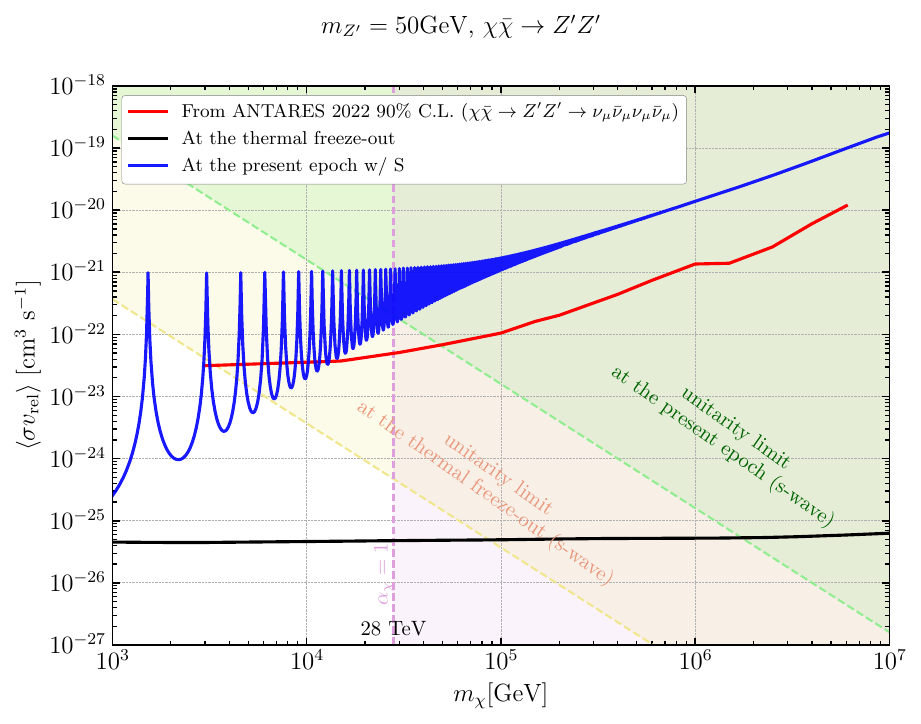}
	\caption{$\Um$ model: Thermally averaged DM annihilation rate $\langle \sigma v_{\rm rel} \rangle$ at the present epoch (blue curve), and the annihilation rate at the thermal freeze-out (black curve)
for $m_{Z'} = 50 \,\rm GeV$. The 90\% C.L. upper limit on $\langle \sigma v_{\rm rel} \rangle$ is given by the red curve using the search for $\chi\bar{\chi}\to Z'Z'\to 2\nu_{\mu}+2\bar{\nu}_{\mu}) $ annihilation in the galactic halo by ANTARES (2101.6 days) with an appropriate scaling factor specific to $U(1)_{L_\mu-L_\tau}$ model.}
	\label{fig:U1_sigvS_mZ50}
\end{figure}

\begin{figure}[H]
	\centering
	\includegraphics[width=0.6\linewidth]{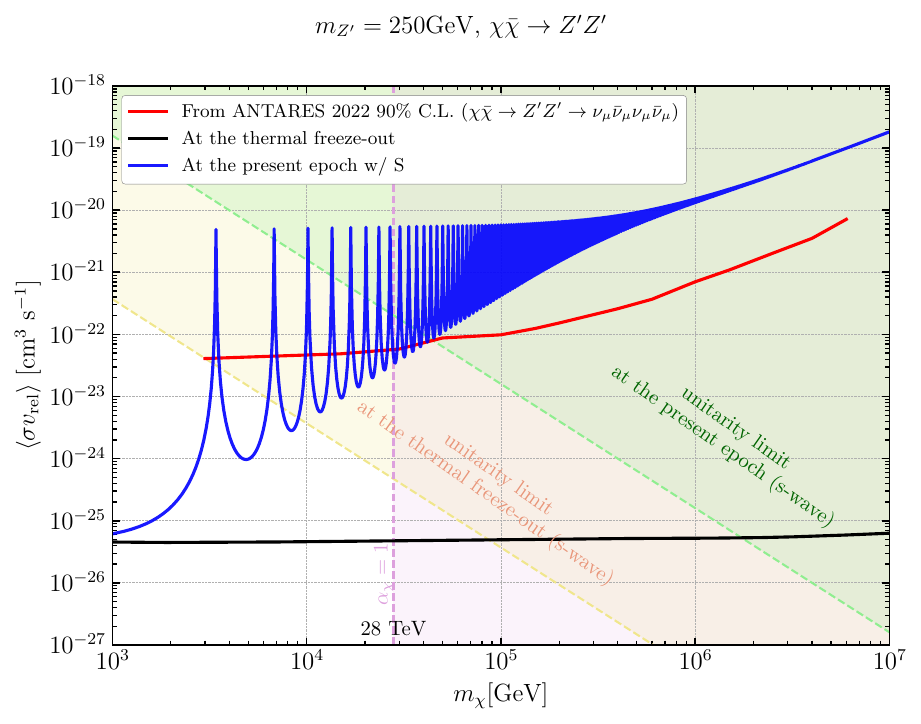}
	\caption{Same as Fig.~\ref{fig:U1_sigvS_mZ50} with  $m_{Z'} = 250 \,\rm GeV$.}
	\label{fig:U1_sigvS_mZ250}
\end{figure}

\begin{figure}[H]
	\centering
	\includegraphics[width=0.6\linewidth]{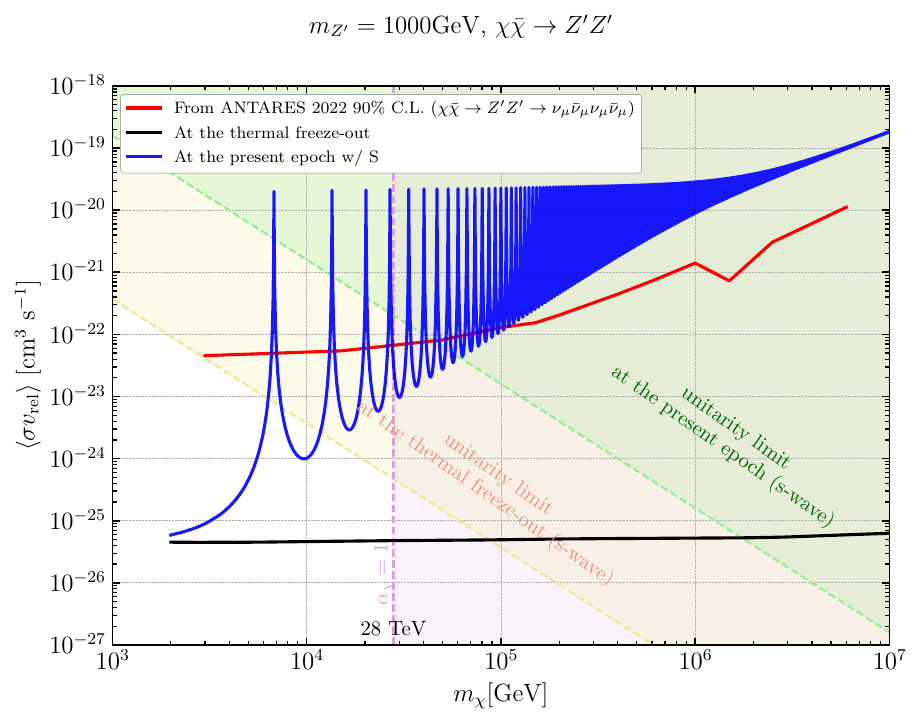}
	\caption{Same as Fig.~\ref{fig:U1_sigvS_mZ50} with  $m_{Z'} = 1000 \,\rm GeV$.}
	\label{fig:U1_sigvS_mZ1000}
\end{figure}

For evaluating $\langle \sigma v_{\rm rel} \rangle$ in the present epoch with Eq.~(\ref{eq:thermal_annihilation}), we note that $m_\chi/T\equiv 2v_0^{-2}\approx 3.7\times 10^6$, which implies that both $K_1(m_\chi/T)$ and $K_2(m_\chi/T)$ are exponentially suppressed. We therefore evaluate the ratio $K_1(\sqrt{s}/T)/K_2^2(m_\chi/T)$ in $\langle \sigma v_{\rm rel} \rangle$ analytically. Using asymptotic approximations for the modified Bessel functions, we obtain
\begin{equation}
   \frac{K_1\!\left(\frac{\sqrt{s}}{T}\right)}{K_2^2\!\left(\frac{m_\chi}{T}\right)}
		\approx  \frac{\sqrt{\frac{\pi T}{2\sqrt{s}}}\;e^{-\sqrt{s}/T}}{\left(\sqrt{\frac{\pi T}{2m_\chi}}\;e^{-m_\chi/T}\right)^2} = \sqrt{\frac{2}{\pi}}\frac{m_\chi}{s^{1/4}\;T^{1/2}}\;e^{\frac{2m_\chi -\sqrt{s}}{T}}\;. 
\end{equation}
With this approximation, $\langle \sigma v_{\rm rel} \rangle$ can be easily calculated. In Figs.~\ref{fig:U1_sigvS_mZ50}, \ref{fig:U1_sigvS_mZ250} and \ref{fig:U1_sigvS_mZ1000}, we present results of the predicted $\langle \sigma v_{\rm rel} \rangle$ both at the thermal freeze-out and the present epoch under $U(1)_{L_\mu-L_\tau}$ model for $10^3\leq m_\chi/{\rm GeV}\leq 10^7$ for $m_{Z'}=50$ GeV and $250$ GeV, respectively, and $2\times 10^3\leq m_\chi/{\rm GeV}\leq 10^7$ for $m_{Z'}=1000$ GeV.

\begin{figure}[H]
	\centering
	\includegraphics[width=0.6\linewidth]{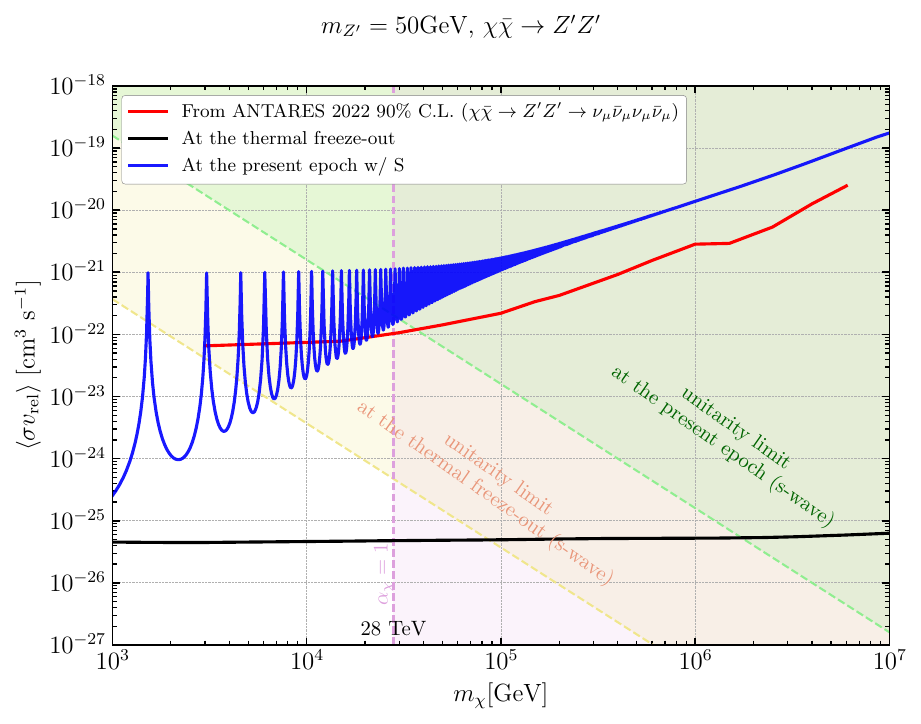}
	\caption{Dark-$Z$ model: Thermally averaged DM annihilation rate $\langle \sigma v_{\rm rel} \rangle$ at the present epoch (blue curve), and the annihilation rate  at  the thermal freeze-out (black curve)
for $m_{Z'} = 50 \,\rm GeV$. The 90\% C.L. upper limit on $\langle \sigma v_{\rm rel} \rangle$ is given by the red curve using the search for $\chi\bar{\chi}\to Z'Z'\to 2\nu_{\mu}+2\bar{\nu}_{\mu}) $ annihilation in the galactic halo by ANTARES (2101.6 days) with an appropriate scaling factor specific to dark-$Z$ model.}
	\label{fig:GenZ_sigvS_mZ50_dirac_Br}
\end{figure}

\begin{figure}[H]
	\centering
	\includegraphics[width=0.6\linewidth]{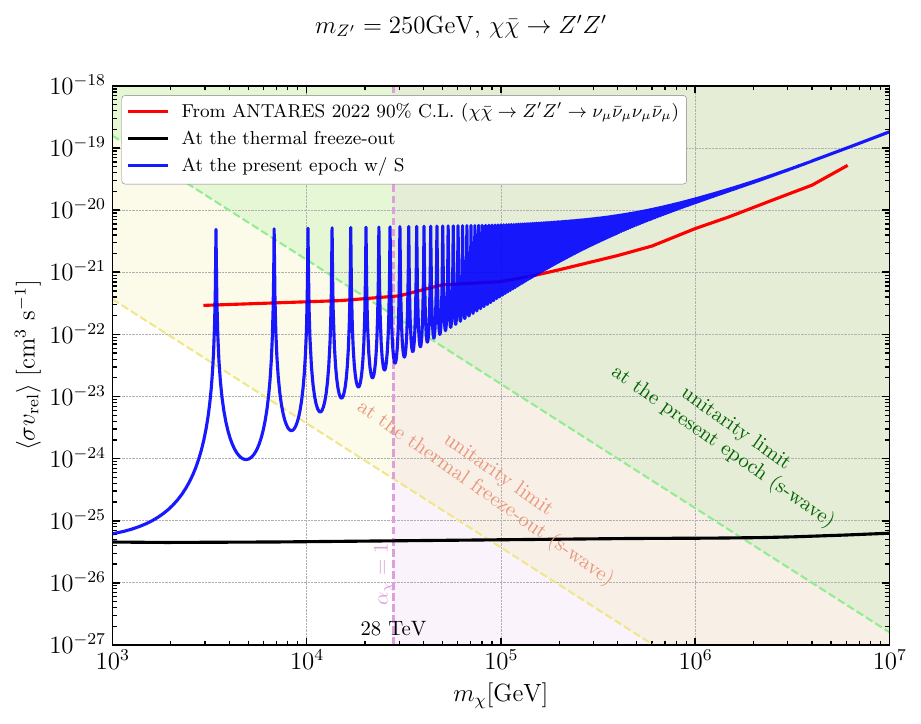}
	\caption{Same as Fig.~\ref{fig:GenZ_sigvS_mZ50_dirac_Br} with $m_{Z'} = 250 \,\rm GeV$.}
	\label{fig:GenZ_sigvS_mZ250_dirac_Br}
\end{figure}

\begin{figure}[H]
	\centering
	\includegraphics[width=0.6\linewidth]{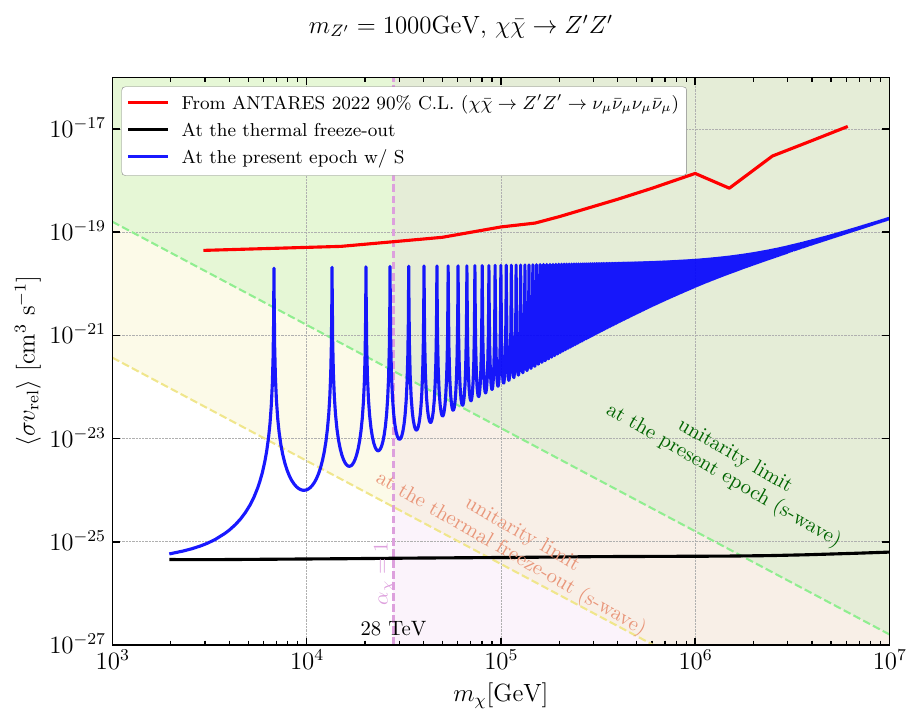}
	\caption{Same as Fig.~\ref{fig:GenZ_sigvS_mZ50_dirac_Br} with $m_{Z'} = 1000 \,\rm GeV$.}
	\label{fig:GenZ_sigvS_mZ1000_dirac_Br}
\end{figure}

To compare ANTARES' $90\%$ C.L. upper bound on $\langle \sigma v_{\rm rel}(\chi\bar{\chi}\to Z'Z'\to 2\nu_{\mu}+2\bar{\nu}_{\mu}) \rangle$ with the above theoretical predictions, we multiply the former with a scaling factor discussed in Appendix~\ref{app:rescale} for obtaining an effective upper bound on $\langle \sigma v_{\rm rel}(\chi\bar{\chi}\to Z'Z') \rangle$ under $U(1)_{L_\mu-L_\tau}$ model.  Let $\langle \sigma v_{\rm rel}\rangle_{Z'}$ be the $90\%$ C.L. upper bound by ANTARES' search, and $\langle \sigma v_{\rm rel}\rangle^{\rm M}_{Z'}$ the effective upper bound on $\langle \sigma v_{\rm rel}(\chi\bar{\chi}\to Z'Z') \rangle$ under a specific model M. It is derived in Appendix~\ref{app:rescale} that
$\langle \sigma v_{\rm rel}\rangle^{\rm M}_{Z'}=\langle \sigma v_{\rm rel}\rangle_{Z'}\cdot 4P_{\mu\mu}/\left(4a(P_{\mu\tau}+P_{\mu\mu})\right)$ for ${\rm M}=U(1)_{L_\mu-L_\tau}$ where $a=1/6$ is the branching ratio of both $Z'\to \nu_{\mu}\bar{\nu}_{\mu}$ and $Z'\to \nu_{\tau}\bar{\nu}_{\tau}$, and $P_{\alpha\beta}$ is the flavor transition probability $\nu_{\alpha}\to \nu_{\beta}$ from source to the detector. For M$=$dark-$Z$, it is derived that $\langle \sigma v_{\rm rel}\rangle^{\rm M}_{Z'}=\langle \sigma v_{\rm rel}\rangle_{Z'}\cdot b^{-1}\cdot P_{\mu\mu}$ with $b$ the branching ratio of $Z'\to \nu_i\bar{\nu}_i$ with $i$ any one of $e, \, \mu$, and $\tau$. See Fig.~\ref{fig:nuBr} for the variation of $b$ as a function of $m_{Z'}$. Specifically,  $b=6.5\times 10^{-2}$, $1.9\times 10^{-2}$, and $1.4\times 10^{-4}$
for $m_{Z'}=50$, $100$, and $1000$ GeV, respectively. For M$=U(1)_{L_\mu-L_\tau}$, the effective upper bounds on $\langle \sigma v_{\rm rel}\rangle^{\rm M}_{Z'}$ by ANTARES are shown in Figs.~\ref{fig:U1_sigvS_mZ50}, \ref{fig:U1_sigvS_mZ250} and \ref{fig:U1_sigvS_mZ1000} for $m_{Z'}=50$ GeV, $250$ GeV, and $1000$ GeV, respectively.
For M$=$dark-$Z$, the corresponding upper bounds on $\langle \sigma v_{\rm rel}\rangle^{\rm M}_{Z'}$ and theoretical predictions on the same quantity are shown in Figs.~\ref{fig:GenZ_sigvS_mZ50_dirac_Br}, \ref{fig:GenZ_sigvS_mZ250_dirac_Br}, and \ref{fig:GenZ_sigvS_mZ1000_dirac_Br}. For $U(1)_{L_\mu-L_\tau}$ model, one can see from Figs.~\ref{fig:U1_sigvS_mZ50} to~\ref{fig:U1_sigvS_mZ1000} that the $m_\chi$ values in the vicinity of each resonant peak are disfavored by ANTARES data. The same is true for dark-$Z$ model with $m_{Z'}=50$ and $250$ GeV as shown in Figs.~\ref{fig:GenZ_sigvS_mZ50_dirac_Br}  and~\ref{fig:GenZ_sigvS_mZ250_dirac_Br}.
For the case of $m_{Z'}=1000$ GeV as shown in Fig.~\ref{fig:GenZ_sigvS_mZ1000_dirac_Br}, ANTARES data is unable to constrain dark-$Z$ model since the branching ratio of $Z'\to \nu\bar{\nu}$ drops to $\mathcal{O}(10^{-4})$ at this $m_{Z'}$.   

\vspace{-0.3cm}

\vspace{-0.3cm}

\vspace{-0.3cm}

\vspace{-0.3cm}

Besides experimental searches, $\langle \sigma v_{\rm rel} \rangle$ is also bounded above by probability conservation, i.e., the unitarity limit as discussed in Ref.~\cite{Griest:1989wd}. For the channel with angular momentum $J$, the upper bound reads   
\begin{equation*}
    (\sigma v_{\rm rel})_J < \frac{4\pi}{v_{\rm rel}}\frac{1}{m_\chi^2}(2J+1) \;.
\end{equation*}
Assuming $S$-wave  ($J=0$) dominance and taking the thermal average, we arrive at 

\begin{equation}
    \langle \sigma v_{\rm rel}\rangle_{\rm total} < 
    \frac{4\sqrt{2\pi}}{m_\chi^2\;v_0}\;.
\label{eq:average_present}
\end{equation}
At the thermal freeze-out, $v_0=\sqrt{2T_f/m_\chi}\equiv \sqrt{2/x_f}$ with $x_f\simeq 20$. For DM annihilation in the galactic halo, $v_0=220$ km/s.  
The upper limits given by Eq.~(\ref{eq:average_present}) at both the thermal freeze-out and the present epoch are shown in Figs.~(\ref{fig:U1_sigvS_mZ50}-\ref{fig:GenZ_sigvS_mZ1000_dirac_Br})
for different values of $m_{Z'}$ and different DM models. 

We note that the radiative bound-state formation (BSF), discussed in Refs.~\cite{vonHarling:2014kha,An:2016gad,Mitridate:2017izz,March-Russell:2008klu,Cirelli:2016rnw,Asadi:2016ybp,Shepherd:2009sa,Smirnov:2019ngs}, provides an additional contribution to $\chi$-$\bar{\chi}$ reaction into multiple $Z'$ final state. This mechanism proceeds with a pair of unbound DM particles forming a bound state and releasing the binding energy with one-$Z'$ emission, i.e., $\chi\bar{\chi}\to(\chi\bar{\chi})_{\rm bound}+Z'$. Subsequently, $(\chi\bar{\chi})^{S=0}_{\rm bound}\to Z'Z'$ and $(\chi\bar{\chi})^{S=1}_{\rm bound}\to 3Z'$.   

Radiative BSF affects our result in two ways. First, the total $\chi-\bar{\chi}$ reaction rate $\langle \sigma_{T} v_{\rm rel}\rangle$ with $\sigma_T=\sigma_{\rm ann}+\sigma_{\rm BSF}$ is a given function of $m_\chi$ for producing the correct thermal relic density $\Omega h^2=0.12$. For a fixed 
$\langle \sigma_{T} v_{\rm rel}\rangle$, the $\alpha_\chi$ value extracted for a given $m_\chi$ would be smaller than that extracted with $\sigma_{T}=\sigma_{\rm ann}$. This leads to a suppression of the neutrino signature through $\chi\bar{\chi}\to Z'Z'\to \nu\bar{\nu}\nu\bar{\nu}$
in the galactic halo. On the other hand, BSF gives rise to additional $Z'$ flux produced by any one of $\chi\bar{\chi}\to(\chi\bar{\chi})_{\rm bound}+Z'$, $(\chi\bar{\chi})^{S=0}_{\rm bound}\to Z'Z'$ and $(\chi\bar{\chi})^{S=1}_{\rm bound}\to 3Z'$. The resulting neutrino spectra are expected to be different from that of $\chi\bar{\chi}\to Z'Z'\to \nu\bar{\nu}\nu\bar{\nu}$. 
Separating BSF induced neutrino spectra from that induced by $\chi\bar{\chi}$ annihilation is a non-trivial experimental question, which is beyond the scope of this work. Nevertheless, the suppression of DM indirect detection signals predicted by $\langle \sigma_T v_{\rm rel} \rangle$ as compared with the corresponding signals predicted by $\langle \sigma_{\rm ann} v_{\rm rel} \rangle$ can be roughly estimated.

First, the $m_\chi$ threshold for BSF is given by
\begin{equation}
\frac{\alpha_\chi^2 m_\chi}{4} \gtrsim m_{Z'},
\label{condition:emitZ'}
\end{equation}
where $\alpha_\chi^2m_\chi/4$ is the $\chi\bar{\chi}$ binding energy. This energy has to be greater than $m_{Z'}$ to enable the process $\chi\bar{\chi}\to(\chi\bar{\chi})_{\rm bound}+Z'$. For \(m_{Z'}=50\), \(250\), and \(1000~\mathrm{GeV}\), the corresponding $m_\chi$ threshold for BSF is \(m_\chi= 5.4\), \(9.2\), and \(14.6~\mathrm{TeV}\), respectively. The quantitative effects of BSF for the similar models as those discussed here have been calculated in~\cite{Cirelli:2016rnw}. For convenience, let us describe these effects using the ratio $r=\langle \sigma_{\rm ann}v_{\rm rel} \rangle ^{\rm IDS}/\langle \sigma_{T}v_{\rm rel} \rangle ^{\rm IDS}$ where IDS stands for indirect detection signals, such as neutrino flux from DM annihilation in the galactic halo. For $m_{Z'}=10$ GeV, it is found in~\cite{Cirelli:2016rnw} that $1.5\leq r\leq 4$ for $5\leq m_\chi/{\rm TeV}\leq 100$. This $m_\chi$ range starts from a value slightly greater than the $m_\chi$ threshold ($\sim 3$ TeV) to that about $30$ times greater than the threshold. In our case, the $m_\chi$ threshold for BSF effect is about $5$ TeV while the largest $m_\chi$ considered here is $28$ TeV (perturbative limit). Since this is a relatively smaller $m_\chi$ range for the variation of BSF effects, we expect the overestimation of our predictions to $\langle \sigma v_{\rm rel} \rangle$ (blue curves in Figs.~(\ref{fig:U1_sigvS_mZ50}-\ref{fig:GenZ_sigvS_mZ1000_dirac_Br})) should not be greater than a factor of $4$.  Hence, the constraining powers of ANTARES search limits (red curves in the same set of figures) would not be spoiled. Finally, the resonant-peak positions of the blue curves, as determined by the condition $m_{Z'}/m_\chi =6\alpha_\chi(m_\chi)/(\pi^2 n^2)$, are shifted due to corrections to  $\alpha_\chi(m_\chi)$ resulting from the inclusion of BSF effects. 

BSF effects not only affect the predictions to $\langle \sigma (\chi\bar{\chi}\to Z' Z') v_{\rm rel}\rangle$ in the present epoch but also the unitarity bound for the same time period. According to the study in~\cite{Smirnov:2019ngs}, the unitarity bound with BSF effects becomes more 
stringent by a factor of $3\sim 4$ for $m_\chi \gtrsim 7$ TeV. For the perturbative regime with $m_\chi < 28$ TeV, the bound on $\langle \sigma (\chi\bar{\chi}\to Z' Z') v_{\rm rel}\rangle$  derived from ANTARES search~\cite{ANTARES:2022aoa} remains more stringent  than the BSF corrected unitarity bound except for the case of dark-$Z$ model with $m_{Z'}=250$ GeV and $1000$ GeV, respectively. For $m_{Z'}=250$ GeV, unitarity bound becomes comparable to the limit derived  from ANTARES' search for $m_\chi$ between $7$ and $28$ TeV. For $m_{Z'}=1000$ GeV, 
only unitarity bound is able to constrain dark-$Z$ model for the same $m_\chi$ range.

\section{Summary and conclusions}
\label{sec:conclusion}

 In this work, we have pointed out that the present-day DM annihilation rate, $\langle\sigma v_{\rm rel }\rangle$, can be significantly enhanced by two distinct mechanisms. The first is resonant enhancement in the process $\chi \bar{\chi} \to Z' \to f\bar{f}$ with  $2m_\chi$ slightly larger than $m_{Z'}$, where $Z'$ is the vector mediator and $f$ the standard model fermion. The second is the Sommerfeld enhancement in the process $\chi \bar{\chi} \to Z'Z' $. The enhancement is significant  when $m_\chi \gg m_{Z'}$. 
 We have demonstrated these two enhancement mechanisms using DM extensions of  $U(1)_{L_\mu-L_\tau}$ and dark-$Z$ models.
 The resonant enhancement scenario with $U(1)_{L_\mu-L_\tau}$ model as an illustrative example is shown to be crucial for the $s$-channel DM annihilation rate $\langle\sigma (\chi\bar{\chi}\to \sum_f f\bar{f}) v_{\rm rel }\rangle$ (with $m_\chi$ in the search range of IceCube and ANTARES) to be large enough for producing the observed thermal relic density.  Certainly, only a limited range of $m_\chi$ and an associated range for $m_{Z'}$ allows the thermal freeze-out mechanism to work.  
Specifically, we have investigated the $m_\chi$ range for the thermal freeze-out with the following combinations of coupling strengths, $(g_\chi,\,g_{Z'})=(1,\,10^{-3})$, $(10^{-1},\,10^{-3})$, $(1,\,10^{-4})$, and $(10^{-0.5},\,10^{-3.5})$. 
The coupling strength $g_{Z'}$ is taken to be smaller than $10^{-3}$ due to the stringent constraint from~\cite{ATLAS:2024uvu} for $m_{Z'}$
between $10$ and $100$ GeV, which corresponds to a $m_\chi$ between $5$ and $50$ GeV. This $m_\chi$ range coincides well with the one searched by IceCube and ANTARES. For $m_\chi=10$ GeV, we have argued the degree of enhancement of
$\langle\sigma (\chi\bar{\chi}\to \sum_f f\bar{f}) v_{\rm rel }\rangle$ in the present epoch is proportional to $(g_\chi\cdot g_{Z'})^{-1}$.  We also pointed out that, for a fixed $g_\chi \cdot g_{Z'}$, a larger $g_{Z'}$ 
allows the thermal freeze-out mechanism to work for a more extended $m_\chi$ range. 

As seen from Figs.~\ref{fig:sigv_gX01gZ0001_and_gX1gZ00001} and~\ref{fig:sigv_gXm05gZm3p5},  IceCube and ANTARES
are capable of constraining $U(1)_{L_\mu-L_\tau}$ model with $\delta_\chi >0$ for at least part of the $m_\chi$ range for $(g_\chi,\,g_{Z'})=(10^{-1},\,10^{-3})$ and $(10^{-0.5},\,10^{-3.5})$, respectively. On the other hand, Fermi-LAT disfavors  $U(1)_{L_\mu-L_\tau}$ for all combinations of $g_\chi$ and
$g_{Z'}$, and the entire $m_\chi$ range in which the thermal freeze-out mechanism works. It is clear that both neutrino and gamma-ray detectors are complementary to collider experiments for probing the new physics coupling $g_{Z'}$. This complementarity stems from the fact that, with $\delta_\chi>0$, a more suppressed $g_{Z'}$ leads to a more enhanced $\langle\sigma v_{\rm rel }\rangle$  in the present epoch.    

For the kinematic regime $m_\chi > m_{Z'}$, the channel $\chi \bar{\chi} \to Z' Z' $ becomes possible.  This annihilation rate $\langle\sigma (\chi \bar{\chi} \to Z' Z') v_{\rm rel}\rangle$ at the present epoch is Sommerfeld enhanced, in particular for $m_\chi\gg m_{Z'}$. 
Such an enhanced rate is testable by recent ANTARES search for  $\chi \bar{\chi} \to Z' Z' \to 2\nu_{\mu} + 2{\bar\nu}_{\mu}$ in the galactic halo~\cite{ANTARES:2022aoa}. 
This search analyzes three cases with $m_{Z'}=50$, $250$, and $1000$ GeV, respectively.  Applying these search results to $U(1)_{L_\mu-L_\tau}$ model, we have demonstrated through Figs.~\ref{fig:U1_sigvS_mZ50} to~\ref{fig:U1_sigvS_mZ1000} that the $m_\chi$ values in the vicinity of each resonant peak are disfavored by ANTARES data. For dark-$Z$ model, the same is true for $m_{Z'}=50$ and $250$ GeV as shown in Figs.~\ref{fig:GenZ_sigvS_mZ50_dirac_Br}  and~\ref{fig:GenZ_sigvS_mZ250_dirac_Br}.
For the case of $m_{Z'}=1000$ GeV as depicted in Fig.~\ref{fig:GenZ_sigvS_mZ1000_dirac_Br}, ANTARES data is unable to constrain dark-$Z$ model due to the suppressed $Z'\to \nu\bar{\nu}$ branching ratio at $\mathcal{O}(10^{-4})$ for this $Z'$ mass. 

We have commented BSF corrections to the neutrino signature induced by $\chi\bar{\chi}\to Z' Z'$ annihilation. Theoretical calculations of such effects have been carried out in~\cite{vonHarling:2014kha,An:2016gad,Mitridate:2017izz,March-Russell:2008klu,Cirelli:2016rnw,Asadi:2016ybp,Shepherd:2009sa,Smirnov:2019ngs}. To test these effects together with the conventional annihilation $\chi\bar{\chi}\to Z' Z'\to$ neutrinos, event selection criteria compatible with experimental energy resolutions must be established, since neutrino spectra induced by $\chi\bar{\chi}\to(\chi\bar{\chi})_{\rm bound}+Z'$, $(\chi\bar{\chi})^{S=0}_{\rm bound}\to Z'Z'$ and $(\chi\bar{\chi})^{S=1}_{\rm bound}\to 3Z'$ with the subsequent $Z'$ decays are generally different from those 
induced by DM annihilation.      

\section*{Acknowledgements}
This work is supported by National Science and
Technology Council, Taiwan, under Grant No. NSTC 114-2112-M-A49 -029.

\appendix

\section[\texorpdfstring{Energy spectrum of neutrinos produced by $\chi\bar{\chi}\to Z'Z'\to \nu \bar{\nu}\nu\bar{\nu}$ }{Energy spectrum of neutrinos produced by chi chibar to Z' Z' to nu bar nu nu barnu}]{Energy spectrum of neutrinos produced by $\chi\bar{\chi}\to Z'Z'\to \nu \bar{\nu}\nu\bar{\nu}$ }
\label{app:4 neutrino spectrum}

For the annihilation of non-relativistic DM, each produced $Z'$ carries a unique energy of $m_\chi$. In the $Z'$ rest frame, the energy and momentum (magnitude) of the neutrino is given by
\begin{equation}    E_\nu^*=p_\nu^*=\frac{m_{Z'}}{2}\;.
\end{equation}
In the lab. frame, the neutrino energy is boosted to 
\begin{equation}
    E_\nu = \gamma E_\nu^* + \beta \gamma p_\nu^* \cos\theta^* 
           = \dfrac{m_{Z'}}{2} \, \gamma \, (1+\beta \cos\theta^*)
           = \dfrac{m_\chi}{2} \, (1+\beta \cos\theta^*) \;,
           \label{E_nulab}
\end{equation}
with $\beta = \sqrt{1-m_{Z'}^2/m_\chi^2}\,,\;\gamma =m_\chi/m_{Z'} \;$, and $\theta^*$ the angle between the neutrino momentum and the momentum of $Z'$ boson 
in the lab. frame.
The lower and upper limits of the neutrino energy are determined by $(-1 \leq \cos \theta^* \leq 1)$. From Eq.~(\ref{E_nulab}), we have
\begin{equation}
   \frac{m_\chi}{2}\, (1-\beta)\leq E_\nu \leq \frac{m_\chi}{2}\, (1+\beta)\;.
\label{eq:enlimits}
\end{equation}
It is useful to express CM frame variable $\cos\theta^*$ in terms of those in the lab. frame. Eq.~(\ref{E_nulab}) gives
\begin{align*}
 \cos\theta^*&=\frac{2E_\nu/m_\chi - 1}{\beta} \;,
 \end{align*}
 which leads to
 \begin{align*}
 \frac{\mathrm{d}\!\cos\theta^*}{\mathrm{d}\!E_\nu}&=\frac{2}{\beta m_\chi}\;.
\end{align*}
Clearly, the neutrino energy spectrum in the lab. frame is determined by the neutrino angular distribution in the CM frame via
\begin{equation}
    \frac{\mathrm{d}\!N}{\mathrm{d}\!E_\nu}=\frac{\mathrm{d}\!N}{\mathrm{d}\!\cos\theta^*}
\frac{\mathrm{d}\!\cos\theta^*}{\mathrm{d}\!E_\nu}
=\frac{2}{\beta m_\chi}\frac{\mathrm{d}\!N}{\mathrm{d}\!\cos\theta^*}\;.
\end{equation}

Since $Z'$-DM coupling is a pure vector interaction, 
one can show that $k_1^{\mu}{\cal M}_{\mu\nu}=k_2^{\nu}{\cal M}_{\mu\nu}=0$ from Ward identity where ${\cal M}_{\mu\nu}\epsilon_{\lambda_1}^{*\mu}(k_1)\epsilon_{\lambda_2}^{*\nu}(k_2)$ is the amplitude for the annihilation $\chi\chi\to Z'Z'$ with $k_1$ and $k_2$ the momenta of outgoing $Z'$ bosons. With $m_\chi\gg m_{Z'}$, i.e., $E_{Z'}\gg m_{Z'}$, the longitudinal polarization vector of $Z'$ satisfies $\epsilon_L^{*\mu}(k_{1,2})=k_{1,2}^{\mu}/m_{Z'}+{\cal O}(m_{Z'}/E_{Z'})$. Hence $\epsilon_L^{*\mu}(k_1){\cal M}_{\mu\nu}=\epsilon_L^{*\nu}(k_2){\cal M}_{\mu\nu}=0$ in the limit $m_{Z'}/m_{\chi}\to 0$. This implies that the produced $Z'$ boson is transversely polarized.   
Hence the neutrino angular distribution in $Z'$ CM frame is given by
\begin{equation*}
    \frac{\mathrm{d}\! N}{\mathrm{d}\!\cos\theta^*} \propto (|\bar{\mathcal{M_+}}|^2+|\bar{\mathcal{M_-}}|^2) =  c(1 + \cos^2 \theta^*)\;,
\end{equation*}
with $c$ the normalization constant. We find $c=3/8$ using the normalization condition 
\begin{equation*}
    \int \mathrm{d}\!\cos\theta^* \frac{\mathrm{d}\!N}{\mathrm{d}\!\cos\theta^*} =1 \;.
\end{equation*}

Therefore
\begin{equation}
\frac{\mathrm{d}\!N}{\mathrm{d}\!E_\nu}
=
\frac{3}{4\beta m_\chi}(1 + \cos^2 \theta^*)=\frac{3}{4\beta m_\chi}\left[1 + \left(\frac{2E_\nu/m_\chi - 1}{\beta}\right)^2\right]  \;[{\rm GeV}]^{-1}\;,
\end{equation}
with lower and upper limits of $E_\nu$ given by Eq.~(\ref{eq:enlimits}). 

\section[The scaling factor for comparing observational upper bounds with theoretical predictions]{The scaling factor for comparing observational upper bounds\\ with theoretical predictions}
\label{app:rescale}

To facilitate our discussions, we denote ${\rm Br}(Z'\to \nu_{\mu}\bar{\nu}_{\mu})={\rm Br}(Z'\to \nu_{\tau}\bar{\nu}_{\tau})=a$ in $U(1)_{L_\mu-L_\tau}$ model. We also denote  
$\langle \sigma v_{\rm rel}(\chi\bar{\chi}\to Z'Z') \rangle$ as  $\langle \sigma v_{\rm rel}\rangle_{Z'}$. ANTARES analyzed the muon neutrino flux (including $\nu_{\mu}$ and $\bar{\nu}_{\mu}$) arriving on the Earth, which is taken to be proportional to $\langle \sigma v_{\rm rel}\rangle_{Z'}\cdot 4P_{\mu\mu}$ where the factor 4 represents the number of final-state neutrinos.  Here $P_{\alpha\beta}$ ($\alpha, \beta=e, \mu, \tau$) denotes the flavor transition probability of $\nu_\beta\to \nu_{\alpha}$ with $\nu_\beta$ the neutrino flavor at the source and $\nu_{\alpha}$
the flavor observed by the terrestrial detector. 

The model prediction to muon neutrino flux on the Earth with $U(1)_{L_\mu-L_\tau}$ model is given as the sum of two distinctive final states resulting from decays of the $Z'$ pair:  
\begin{enumerate}[label=(\roman*)]
\item both $Z'$ bosons decaying to neutrinos with the final state $\nu_{l}\bar{\nu}_{l} + \nu_{l'}\bar{\nu}_{l'}$ where $\nu_l,\nu_{l^{\prime}}=\nu_\mu \ {\rm or} \ \nu_{\tau}$. The muon neutrino flux arriving on the Earth is proportional to $\langle \sigma v_{\rm rel}\rangle^{\rm M}_{Z'}\cdot 4\cdot (2a)^2\cdot (P_{\mu\tau}+P_{\mu\mu})/2$. Here $\langle \sigma v_{\rm rel}\rangle^{\rm M}_{Z'}$ is the model prediction to $\langle \sigma v_{\rm rel}\rangle_{Z'}$ and the following factor of $4$ denotes the total number of neutrinos resulting from both $Z'$ decays, $2a$ is the branching fraction of $Z'$ decaying into neutrinos and $(P_{\mu\mu}+P_{\mu\tau})/2$ is the average neutrino flavor transition probability;  
\item only one $Z'$ boson decaying to neutrinos with the final state $l^+l^- + \nu_{l'}\bar{\nu}_{l'}$ where $l=\mu \ {\rm or} \ \tau$, and $\nu_{l^{\prime}}=\nu_\mu \ {\rm or} \ \nu_{\tau}$.  The corresponding muon neutrino flux arriving on the Earth is then proportional to $\langle \sigma v_{\rm rel}\rangle^{\rm M}_{Z'}\cdot 2\cdot 2\cdot (2a)\cdot (1-2a)\cdot (P_{\mu\tau}+P_{\mu\mu})/2$. The first factor following $\langle \sigma v_{\rm rel}\rangle^{\rm M}_{Z'}$ is $2$ since only one $Z'$ decays to neutrinos. The second factor of $2$ accounts for both final-state combinations, $l^+l^- + \nu_{l'}\bar{\nu}_{l'}$ and $ \nu_{l'}\bar{\nu}_{l'}+l^+l^-$. 

\end{enumerate}
The total muon neutrino flux on the Earth is then proportional to $\langle \sigma v_{\rm rel}\rangle^{\rm M}_{Z'}\cdot 4a(P_{\mu\tau}+P_{\mu\mu})$. We note that this prediction is to be matched with the experimental upper bound from the search for $\langle \sigma v_{\rm rel} \rangle_{Z'} \cdot 4P_{\mu\mu}$. Hence $\langle \sigma v_{\rm rel}\rangle^{\rm M}_{Z'}=\langle \sigma v_{\rm rel}\rangle_{Z'}\cdot 4P_{\mu\mu}/\left(4a(P_{\mu\tau}+P_{\mu\mu})\right)$. Therefore the scaling factor $a^{-1}\cdot P_{\mu\mu}/(P_{\mu\mu}+P_{\mu\tau})$ has to be multiplied to ANTARES' bound on $\langle \sigma v_{\rm rel}\rangle_{Z'}$
for obtaining an effective upper bound of $\langle \sigma v_{\rm rel}\rangle^{\rm M}_{Z'}$ based upon $U(1)_{L_\mu-L_\tau}$ model. For those mass values searched by ANTARES~\cite{ANTARES:2022aoa}, i.e., $m_{Z'}=50$, $100$, and $1000$ GeV, respectively, we have $a=1/6$. 

For the dark $Z$ model, we take ${\rm Br}(Z'\to \nu_e\bar{\nu}_e)={\rm Br}(Z'\to \nu_{\mu}\bar{\nu}_{\mu})={\rm Br}(Z'\to \nu_{\tau}\bar{\nu}_{\tau})=b$. We repeat derivations in items (i) and (ii) by replacing $(2a)^2$ by $(3b)^2$, $(2a)\cdot (1-2a)$ by $(3b)\cdot (1-3b)$ and finally $(P_{\mu\tau}+P_{\mu\mu})/2$ by $(P_{\mu\tau}+P_{\mu\mu}+P_{\mu e})/3\equiv 1/3$. We then obtain the scaling factor as $b^{-1}\cdot P_{\mu\mu}$. The numerical value for $b$ is $6.5\times 10^{-2}$, $1.9\times 10^{-2}$, and $1.4\times 10^{-4}$
for $m_{Z'}=50$, $100$, and $1000$ GeV, respectively.

The numerical values of $P_{\alpha\beta}$ are given by~\cite{Jason:2023}
\begin{equation}
P_{\alpha \beta}=
\begin{pmatrix}
0.55 & 0.18 & 0.27 \\
0.18 & 0.44 & 0.38 \\
0.27 & 0.38 & 0.35
\end{pmatrix} \;.
\label{eq:flavor_transition}
\end{equation}
 We therefore obtain,   
$a^{-1}\cdot P_{\mu\mu}/(P_{\mu\mu}+P_{\mu\tau})=3.2$ for $U(1)_{L_\mu-L_\tau}$ model and $b^{-1}\cdot P_{\mu\mu}=6.8$, $2.3\times 10^1$, and $3.1\times 10^3$ for the dark-$Z$ model with $m_{Z'}=50$, $100$, and $1000$ GeV, respectively.

\appendix


\begin{thebibliography}{99}

\bibitem{Gunn:1978}
J.E. Gunn, B.W. Lee, I. Lerche, D.N. Schramm, and G. Steigman, Astrophys. J. \textbf{223}, 1015 (1978).
\bibitem{Stecker:1978}
F.W. Stecker, Astrophys. J. \textbf{223}, 1032 (1978).
\bibitem{Zeldovich:1980}
Y.B. Zeldovich, A.A. Klypin, M.Y. xKhlopov, and V.M. Chechetkin, [Yad. Fiz. \textbf{31}, 1286 (1980)]; Sov. J. Nucl. Phys. \textbf{31}, 664 (1980).
\bibitem{Ackermann:2011}
M. Ackermann \textit{et al.} (Fermi-LAT Collaboration), Phys. Rev. Lett. \textbf{107}, 241302 (2011).
\bibitem{Abbasi:2011}
R. Abbasi \textit{et al.} (IceCube Collaboration), arXiv:1111.2738.
\bibitem{AAbdo:2010}
A.A. Abdo \textit{et al.}, Phys. Rev. Lett. \textbf{104}, 091302 (2010).
\bibitem{Abramowski:2011}
A. Abramowski \textit{et al.} (HESS Collaboration), Astropart. Phys. \textbf{34}, 608 (2011).
\bibitem{Vivier:2011}
M. Vivier (The Veritas Collaboration), arXiv:1110.6615.
\bibitem{Ajello:2011}
M. Ajello \textit{et al.} [Fermi LAT],
Phys. Rev. D \textbf{84}, 032007 (2011) doi:10.1103/PhysRevD.84.032007[arXiv:1107.4272 [astro-ph.HE]].
\bibitem{Abdo:2010}
A.A. Abdo \textit{et al.} (Fermi-LAT Collaboration), J. Cosmol. Astropart. Phys. \textbf{04} (2010) 014.
\bibitem{Tanaka:2011}
T. Tanaka \textit{et al.} (Super-Kamiokande Collaboration), Astrophys. J. \textbf{742}, 78 (2011).
\bibitem{Aleksic:2011}
J. Aleksic \textit{et al.} (The MAGIC Collaboration), J. Cosmol. Astropart. Phys. \textbf{06} (2011) 035.
\bibitem{Aleksic:2010}
J. Aleksic \textit{et al.} (The MAGIC Collaboration), Astrophys. J. \textbf{710}, 634 (2010).
\bibitem{Abbasi:2011kcp}
R. Abbasi \textit{et al.} (IceCube Collaboration), Phys. Rev. D \textbf{84}, 022004 (2011).
\bibitem{Abbasi:2023}
R. Abbasi \textit{et al.} (IceCube Collaboration), Phys. Rev. D \textbf{108}, 102004 (2023).
\bibitem{IceCube:2025fcn}
R.~Abbasi \textit{et al.} (IceCube Collaboration),
arXiv:2511.00918.
\bibitem{Gozzini:2021}
S. R. Gozzini on behalf of the ANTARES and KM3NeT Collaborations, J. Instrum. \textbf{16}, (2021) C09006.

\bibitem{Gozzini:2023nka}
S.~R.~Gozzini \textit{et al.} [ANTARES],
PoS \textbf{ICRC2023}, 1375 (2023)
doi:10.22323/1.444.1375

\bibitem{KM3NeT:2024xca}
S.~Aiello \textit{et al.} [KM3NeT],
JCAP \textbf{03}, 058 (2025)
doi:10.1088/1475-7516/2025/03/058
[arXiv:2411.10092 [astro-ph.HE]].
\bibitem{Adriani:2009}
O. Adriani \textit{et al.} (PAMELA Collaboration), Nature (London) \textbf{458}, 607 (2009).
\bibitem{Adriani:2010}
O. Adriani \textit{et al.} (PAMELA Collaboration), Phys. Rev. Lett. \textbf{105}, 121101 (2010).
\bibitem{Ackermann:2010}
M. Ackermann \textit{et al.} (Fermi LAT Collaboration), Phys. Rev. D \textbf{82}, 092004 (2010).
\bibitem{AckermannFermi:2012}
M. Ackermann \textit{et al.} (Fermi LAT Collaboration), Phys. Rev. Lett. \textbf{108}, 011103 (2012).
\bibitem{AckermannLAT:2012}
M. Ackermann \textit{et al.} (LAT Collaboration), Phys. Rev. D \textbf{86}, 022002 (2012).
\bibitem{Aharonian:2008}
F. Aharonian \textit{et al.} (H.E.S.S. Collaboration), Phys. Rev. Lett. \textbf{101}, 261104 (2008).
\bibitem{Aharonian:2009}
F. Aharonian \textit{et al.} (H.E.S.S. Collaboration), Astron. Astrophys. \textbf{508}, 561 (2009).

\bibitem{Aartsen:2017}
M. Aartsen {\it et al.} (IceCube Collaboration), J. Instrum. \textbf{12}, P03012 (2017).

\bibitem{ANTARES:2011hfw}
M.~Ageron \textit{et al.} (ANTARES Collaboration),
Nucl. Instrum. Meth. A \textbf{656}, 11-38 (2011).

\bibitem{Pospelov:2007mp}
M.~Pospelov, A.~Ritz and M.~B.~Voloshin,
Phys. Lett. B \textbf{662}, 53-61 (2008)
doi:10.1016/j.physletb.2008.02.052
[arXiv:0711.4866 [hep-ph]].

\bibitem{Arkani-Hamed:2008hhe}
N.~Arkani-Hamed, D.~P.~Finkbeiner, T.~R.~Slatyer and N.~Weiner,
Phys. Rev. D \textbf{79}, 015014 (2009)
doi:10.1103/PhysRevD.79.015014
[arXiv:0810.0713 [hep-ph]].

\bibitem{Pospelov:2008jd}
M.~Pospelov and A.~Ritz, 
Phys. Lett. B \textbf{671}, 391-397 (2009)
doi:10.1016/j.physletb.2008.12.012
[arXiv:0810.1502 [hep-ph]].

\bibitem{Rothstein:2009pm}
I.~Z.~Rothstein, T.~Schwetz and J.~Zupan,
JCAP \textbf{07}, 018 (2009)
doi:10.1088/1475-7516/2009/07/018
[arXiv:0903.3116 [astro-ph.HE]].

\bibitem{vandenAarssen:2012vpm}
L.~G.~van den Aarssen, T.~Bringmann and C.~Pfrommer,
Phys. Rev. Lett. \textbf{109}, 231301 (2012)
doi:10.1103/PhysRevLett.109.231301
[arXiv:1205.5809 [astro-ph.CO]].

\bibitem{Dasgupta:2012bd}
B.~Dasgupta and R.~Laha,
Phys. Rev. D \textbf{86}, 093001 (2012)
doi:10.1103/PhysRevD.86.093001
[arXiv:1206.1322 [hep-ph]].

\bibitem{Steigman:2012}
G. Steigman, B. Dasgupta, and J. F. Beacom, Phys. Rev. D \textbf{86}, 023506 (2012).

\bibitem{Murayama:2009}
M.~Ibe, H.~Murayama, and T. T. Yanagida, Phys. Rev. D \textbf{79}, 095009 (2009).

\bibitem{Cassel:2010}
S. Cassel, J. Phys. G: Nucl. Part. Phys. \textbf{37}, 105009 (2010).

\bibitem{Slatyer:2010}
T. R. Slatyer, J. Cosmol. Astropart. Phys. \textbf{02}, 028 (2010).

\bibitem{TuLin:2012}
T. Lin, H. B. Yu, and K. M. Zurek, Phys. Rev. D \textbf{85}, 063503 (2012).

\bibitem{TuLin:2013}
S. Tulin, H. B. Yu, and M. Zurek, Phys. Rev. D \textbf{87}, 115007 (2013).

\bibitem{JFeng1:2010}
J. L. Feng, M. Kaplinghat, and H. B. Yu, Phys. Rev. D \textbf{82}, 083525 (2010).

\bibitem{JFeng2:2010}
J. L. Feng, M. Kaplinghat, and H. B. Yu, Phys. Rev. Lett. \textbf{104}, 151301 (2010).

\bibitem{Bringmann:2017}
T. Bringmann, F. Kahlhoefer, K. S.-Hoberg, and P. Walia, Phys. Rev. Lett. \textbf{118}, 141802 (2017).

\bibitem{He1:1991}
X.~G.~He, G.~C.~Joshi, H.~Lew and R.~R.~Volkas,
Phys. Rev. D \textbf{43}, 22-24 (1991).
\bibitem{He2:1991}
X. G. He, G. C. Joshi, H. Lew, and R. R. Volkas, Phys. Rev. D \textbf{44}, 2118 (1991).
\bibitem{Ma:2002}
E. Ma, D. P. Roy, and S. Roy, Phys. Lett. B \textbf{525}, 101 (2002).
\bibitem{Baek:2001}
S. Baek, N. G. Deshpande, X. G. He, and P. Ko, Phys. Rev. D \textbf{64}, 055006 (2001).
\bibitem{Salvioni:2010}
E. Salvioni, A. Strumia, G. Villadoro, and F. Zwirner, J. High Energy Phys. \textbf{03} (2010) 010.
\bibitem{Heeck:2011}
J. Heeck and W. Rodejohann, Phys. Rev. D \textbf{84}, 075007 (2011).
\bibitem{Harigaya:2014}
K. Harigaya, T. Igari, M. M. Nojiri, M. Takeuchi, and K. Tobe, J. High Energy Phys. \textbf{03} (2014) 105.
\bibitem{Bauer:2018}
M. Bauer, P. Foldenauer, and J. Jaeckel, J. High Energy Phys. \textbf{07} (2018) 094.
\bibitem{Amaral:2021}
D. W. P. Amaral, D. G. Cerdeno, A. Cheek, and P.
Foldenauer, Eur. Phys. J. C \textbf{81}, 861 (2021).
\bibitem{Greljo:2022}
A. Greljo, Y. Soreq, P. Stangl, A. E. Thomsen, and J. Zupan, J. High Energy Phys. \textbf{04} (2022) 151.
\bibitem{Langacker:2009}
P. Langacker, Rev. Mod. Phys. \textbf{81}, 1199 (2009).
\bibitem{Foldenauer:2019}
P. Foldenauer, Phys. Rev. D \textbf{99}, 035007 (2019).
\bibitem{Asai:2021}
K. Asai, S. Okawa, and K. Tsumura, J. High Energy Phys. \textbf{03} (2021) 047.
\bibitem{Holst:2022}
I. Holst, D. Hooper, and G. Krnjaic, Phys. Rev. Lett. \textbf{128}, 141802 (2022).
\bibitem{Drees:2022}
M. Drees and W. Zhao, Phys. Lett. B \textbf{827}, 136948 (2022).
\bibitem{Hapitas:2022}
T. Hapitas, D. Tuckler, and Y. Zhang, Phys. Rev. D \textbf{105}, 016014 (2022).
\bibitem{Heeck:2022}
J. Heeck and A. Thapa, Eur. Phys. J. C \textbf{82}, 480 (2022).

\bibitem{Babu1998}
K. S. Babu, C. F. Kolda, and J. March-Russell, Phys. Rev. D \textbf{57}, 6788 (1998).

\bibitem{Davoudiasl2012}
H. Davoudiasl, H. S. Lee, and W. J. Marciano, Phys. Rev. D \textbf{85}, 115019 (2012).

\bibitem{Davoudiasl2013}
H. Davoudiasl, H. S. Lee, I. Lewis, and W. J. Marciano, Phys. Rev. D \textbf{88}, 015022 (2013).
\bibitem{Chen:2015bwa}
C.~S.~Chen, G.~L.~Lin and Y.~H.~Lin,
J. Cosmol. Astropart. Phys. \textbf{01}, 013 (2016).

\bibitem{Lee:2020tpn}
F.~F.~Lee, G.~L.~Lin and V.~Q.~Nhat,
Phys. Rev. D \textbf{103}, no.1, 015016 (2021).

\bibitem{YenHsun:2021}
G.-L. Lin and Y.-H. Lin, Phys. Rev. D \textbf{104}, 063021 (2021).

\bibitem{ANTARES:2022aoa}
A.~Albert \textit{et al.} [ANTARES],
JCAP \textbf{06}, no.06, 028 (2022)
doi:10.1088/1475-7516/2022/06/028
[arXiv:2203.06029 [astro-ph.HE]].

\bibitem{Ackermann:2015}
M.~Ackermann {\it et al.} (Fermi-LAT Collaboration), Phys. Rev. Lett. \textbf{115}, 231301 (2015).
\bibitem{Abdallah:2020}
H. Abdallah {\it et al.} (H.E.S.S. Collaboration), Phys. Rev. D \textbf{102}, 062001 (2020).

\bibitem{Aguillard:2025}
D.~P.~Aguillard \textit{et al.} [Muon g-2],
Phys. Rev. Lett. \textbf{135}, no.10, 101802 (2025).

\bibitem{Aliberti:2025}
R.~Aliberti, T.~Aoyama, E.~Balzani, A.~Bashir, G.~Benton, J.~Bijnens, V.~Biloshytskyi, T.~Blum, D.~Boito and M.~Bruno \textit{et al.},
Phys. Rept. \textbf{1143}, 1-158 (2025).
\bibitem{Fayet:2007}
P. Fayet, Phys. Rev. D \textbf{75}, 115017 (2007).

\bibitem{Pospelov:2009}
M. Pospelov, Phys. Rev. D \textbf{80}, 095002 (2009).
\bibitem{BaBar:2009tre}
B.~Aubert \textit{et al.} [BaBar],
[arXiv:0902.2176 [hep-ex]].
%
\bibitem{Essig:2009}
R. Essig, P. Schuster, and N. Toro, Phys. Rev. D \textbf{80}, 015003
(2009).
\bibitem{COHERENT:2017ipa}
D.~Akimov \textit{et al.} [COHERENT],
Science \textbf{357}, no.6356, 1123-1126 (2017)
doi:10.1126/science.aao0990
[arXiv:1708.01294 [nucl-ex]].
%
\bibitem{Agostini:2019}
M.~Agostini \textit{et al.} [Borexino],
Phys. Rev. D \textbf{100}, no.8, 082004 (2019)
doi:10.1103/PhysRevD.100.082004
[arXiv:1707.09279 [hep-ex]].

\bibitem{Abdullah:2018}
M.~Abdullah, J.~B.~Dent, B.~Dutta, G.~L.~Kane, S.~Liao and L.~E.~Strigari,
Phys. Rev. D \textbf{98}, no.1, 015005 (2018)
doi:10.1103/PhysRevD.98.015005
[arXiv:1803.01224 [hep-ph]].
\bibitem{ATLAS:2024uvu}
G.~Aad \textit{et al.} [ATLAS],
Phys. Rev. D \textbf{110}, no.7, 072008 (2024)
doi:10.1103/PhysRevD.110.072008
[arXiv:2402.15212 [hep-ex]].

\bibitem{Altmannshofer:2014}
 W. Altmannshofer, S. Gori, M. Pospelov, and I. Yavin, Phys. Rev. Lett. \textbf{113}, 091801 (2014).
\bibitem{Mishra:1991}
S. R. Mishra \textit{et al.} (CCFR Collaboration), Phys. Rev. Lett. \textbf{66}, 3117 (1991).
\bibitem{Kelso:2016qqj}
C.~Kelso, C.~Savage, M.~Valluri, K.~Freese, G.~S.~Stinson and J.~Bailin,
JCAP \textbf{08}, 071 (2016)
doi:10.1088/1475-7516/2016/08/071
[arXiv:1601.04725 [astro-ph.GA]].
\bibitem{Drukier:1986tm}
A.~K.~Drukier, K.~Freese and D.~N.~Spergel,
Phys. Rev. D \textbf{33}, 3495-3508 (1986)
doi:10.1103/PhysRevD.33.3495

\bibitem{Gondolo:1990dk}
P.~Gondolo and G.~Gelmini,
Nucl. Phys. B \textbf{360}, 145-179 (1991).
\bibitem{Srednicki:1988ce}
M.~Srednicki, R.~Watkins and K.~A.~Olive,
Nucl. Phys. B \textbf{310}, 693 (1988)
doi:10.1016/0550-3213(88)90099-5

\bibitem{Griest:1990kh}
K.~Griest and D.~Seckel,
Phys. Rev. D \textbf{43}, 3191-3203 (1991).

\bibitem{Zyla:2020}
P.A. Zyla \textit{et al.} (Particle Data Group), Prog. Theor. Exp. Phys. \textbf{2020}, 083C01 (2020).

\bibitem{Eckert:2022}
D.~Eckert, S.~Ettori, A.~Robertson, R.~Massey, E.~Pointecouteau, D.~Harvey and I.~G.~McCarthy,
Astron.\ Astrophys.\ \textbf{666}, A41 (2022)
doi:10.1051/0004-6361/202243205.

\bibitem{Andrade:2020lqq}
K.~E.~Andrade, J.~Fuson, S.~Gad-Nasr, D.~Kong, Q.~Minor, M.~G.~Roberts and M.~Kaplinghat,
Mon. Not. Roy. Astron. Soc. \textbf{510}, no.1, 54-81 (2021)
doi:10.1093/mnras/stab3241
[arXiv:2012.06611 [astro-ph.CO]].

\bibitem{ODonnell:2025pkw}
J.~H.~O'Donnell, T.~E.~Jeltema, M.~G.~Roberts, J.~Nightingale, A.~Flowers and D.~Aldas,
Phys. Rev. D \textbf{113}, no.6, 063531 (2026)
doi:10.1103/hfgd-245k
[arXiv:2508.20179 [astro-ph.CO]].

\bibitem{Yang:2024}
S.~Yang, F.~Jiang, A.~Benson, Y.~M.~Zhong, C.~Mace, X.~Du, Z.~C.~Zeng, A.~H.~G.~Peter and M.~S.~Fischer,
Mon.\ Not.\ Roy.\ Astron.\ Soc.\ \textbf{533}, 4007-4022 (2024)
doi:10.1093/mnras/stae2038.

\bibitem{Lin:2023nsm}
Y.~H.~Lin, T.~H.~Tsai, G.~L.~Lin, H.~T.~K.~Wong and M.~R.~Wu,
Phys. Rev. D \textbf{108}, no.8, 083013 (2023)
doi:10.1103/PhysRevD.108.083013
[arXiv:2307.03522 [hep-ph]].

%
\bibitem{Drees:2021rsg}
M.~Drees and W.~Zhao,
Phys. Lett. B \textbf{827}, 136948 (2022)
doi:10.1016/j.physletb.2022.136948
[arXiv:2107.14528 [hep-ph]].
%
\bibitem{Griest:1989wd}
K.~Griest and M.~Kamionkowski,
Phys. Rev. Lett. \textbf{64}, 615 (1990)
doi:10.1103/PhysRevLett.64.615

\bibitem{vonHarling:2014kha}
B.~von Harling and K.~Petraki,
JCAP \textbf{12} (2014), 033
doi:10.1088/1475-7516/2014/12/033
[arXiv:1407.7874 [hep-ph]].

\bibitem{An:2016gad}
H.~An, M.~B.~Wise and Y.~Zhang,
Phys. Rev. D \textbf{93} (2016) no.11, 115020
doi:10.1103/PhysRevD.93.115020
[arXiv:1604.01776 [hep-ph]].

\bibitem{Mitridate:2017izz}
A.~Mitridate, M.~Redi, J.~Smirnov and A.~Strumia,
JCAP \textbf{05} (2017), 006
doi:10.1088/1475-7516/2017/05/006
[arXiv:1702.01141 [hep-ph]].

\bibitem{March-Russell:2008klu}
J.~D.~March-Russell and S.~M.~West,
Phys. Lett. B \textbf{676} (2009), 133-139
doi:10.1016/j.physletb.2009.04.010
[arXiv:0812.0559 [astro-ph]].


\bibitem{Cirelli:2016rnw}
M.~Cirelli, P.~Panci, K.~Petraki, F.~Sala and M.~Taoso,
JCAP \textbf{05}, 036 (2017)
doi:10.1088/1475-7516/2017/05/036
[arXiv:1612.07295 [hep-ph]].

\bibitem{Asadi:2016ybp}
P.~Asadi, M.~Baumgart, P.~J.~Fitzpatrick, E.~Krupczak and T.~R.~Slatyer,
JCAP \textbf{02} (2017), 005
doi:10.1088/1475-7516/2017/02/005
[arXiv:1610.07617 [hep-ph]].

\bibitem{Shepherd:2009sa}
W.~Shepherd, T.~M.~P.~Tait and G.~Zaharijas,
Phys. Rev. D \textbf{79} (2009), 055022
doi:10.1103/PhysRevD.79.055022
[arXiv:0901.2125 [hep-ph]].

\bibitem{Smirnov:2019ngs}
J.~Smirnov and J.~F.~Beacom,
Phys. Rev. D \textbf{100} (2019) no.4, 043029
doi:10.1103/PhysRevD.100.043029
[arXiv:1904.11503 [hep-ph]].

\bibitem{Jason:2023} 
K.-C. Lai, C. S. J. Leung, and G.-L. Lin, Phys. Rev. D \textbf{107}, 043017 (2023).


\end{thebibliography}
\end{document}